\documentclass[11pt]{article}
\usepackage[letterpaper,margin=1in]{geometry}
\usepackage[T1]{fontenc}
\usepackage[utf8]{inputenc}
\usepackage{lmodern}
\usepackage{microtype}
\usepackage{amsmath,amssymb}
\usepackage{amsthm}
\usepackage{booktabs,tabularx,array}
\newtheorem{proposition}{Proposition}  
\newtheorem{lemma}{Lemma}
\newtheorem{remark}{Remark}
\usepackage{graphicx}
\usepackage{subcaption}
\usepackage[numbers,sort&compress]{natbib}
\usepackage[colorlinks=true,allcolors=blue]{hyperref}
\usepackage{authblk}
\usepackage{enumitem}
\title{Why physics-informed neural networks smear shocks: an analysis of the $L^2$ residual loss}
\author[1*]{Kheir-eddine Otmani}
\author[2]{Abdelhalim Azzouz}
\author[3]{Nourelhouda Groun}
\author[4]{Esteban Ferrer}

\affil[1]{Department of Mathematics, University Center of El Bayadh Nour El Bachir, El Bayadh, Algeria}
\affil[2]{Department of Mathematics, University Salhi Ahmed, Naama, Algeria}
\affil[3]{Department of Mathematics, University Mohamed Khider Biskra, Biskra, Algeria.}
\affil[4]{ETSIAE-UPM - School of Aeronautics, Universidad Politécnica de Madrid, Plaza Cardenal Cisneros 3, E-28040, Madrid, Spain}
\affil[*]{Address correspondence to: k.otmani@cu-elbayadh.dz}
\date{}
\begin{document}
\maketitle

\begin{abstract}
For conservation laws with low viscosity, physics-informed neural networks (PINNs) typically predict smeared shocks, yet the exact solution has zero residual and is therefore a minimizer of the $L^2$ residual loss. A viscous shock can be described as a smooth transition between two states, characterized by its width and by its shape, the form of the curve that connects the two states. In this study, we compute the residual energy of a traveling viscous shock as a function of its width $\ell$ and its shape. For a shock with the exact shape, the energy is zero at the viscous width $\ell^*$, peaks at $3\ell^*$, which acts as a barrier, and decreases for wider shocks. A shock wider than $3\ell^*$ therefore lowers the loss by widening further, although the global minimizer is the sharp shock $\ell=\ell^*$. For a shock with a shape different from the exact one, this barrier exists only if the shape is close to the exact one. Otherwise, widening lowers the loss at every width. We measure this closeness with a coefficient $\rho_{\rm s}\le1$, equal to $1$ for the exact shape, and the barrier exists when $\rho_{\rm s}>\sqrt3/2$. The $L^1$ residual has no such barrier. We test these results on $60$ trained networks, for Burgers' equation and a two-dimensional Riemann problem of the Euler equations. With the $L^2$ loss, a Burgers shock becomes sharp only after its shape is close to the exact one, and most $L^2$ Burgers networks never reach this shape. With the same loss, most Euler shocks reach a shape close to the exact one early but stay wider than the barrier. A Huber loss, which acts like the $L^1$ residual where the residual is large, makes most Burgers shocks sharp, but not better placed.
\end{abstract}


\section{Introduction}

Physics-informed neural networks (PINNs) approximate the solution of a partial differential equation (PDE) by a
neural network trained to minimize the PDE residual at a set of collocation points, together with the loss of
initial and boundary data \cite{raissi2019pinn,karniadakis2021piml}. The approach is mesh-free and handles forward
and inverse problems in the same framework, and it is now used in many scientific fields. Problems whose solutions
develop shocks remain challenging. For hyperbolic conservation laws and their low-viscosity regularisations,
standard PINNs smear or misplace discontinuities, or fail to converge
\cite{Fuks_2020,mao2020highspeed,abbasi2025shockreview}. A recent review and benchmark concludes that PINNs
have not yet matched classical shock-capturing schemes on such problems \cite{abbasi2025shockreview}.

Many remedies have been proposed. Most of them keep the pointwise residual and change how it is used:
\textbf{Regularization} adds artificial viscosity, either a global value or a value learned locally around the shock \cite{Fuks_2020,coutinho2022alav}. \textbf{Reweighting} gives each collocation point a weight based on a chosen criterion. Examples are self-adaptive weighting methods \cite{mcclenny2023sapinn}, weighting methods that balance gradient magnitudes \cite{wang2021gradientpathologies},
gradient-based weighting \cite{kapoor2023gradientweighted}, weighting that reduces the residual in compression regions \cite{liu2024pinnswe}. 
\textbf{Resampling} changes where the residual is evaluated that is points clustered around the discontinuity
\cite{mao2020highspeed} or added where the residual is large \cite{lu2021deepxde,wu2023sampling,diab2021bl},  or moved onto the shock by a learned deformation of the domain \cite{thakur2026ftpinn}.
A smaller category of methods changes the formulation itself such as conservative and domain-decomposed PINNs
\cite{jagtap2020cpinn,jagtap2022supersonic, HAN2025309}, variational and weak forms \cite{kharazmi2021hpvpinn,deryck2024wpinn},
integral formulations \cite{wang2026cipinn}, finite-volume losses with Godunov fluxes \cite{cassia2024godunov}, and
entropy conditions integrated into the loss \cite{patel2022thermo,deryck2024wpinn,diab2021bl}.
Each of these methods reports improvements on its own test cases, but the field lacks an explanation of why
the standard loss fails at a shock, and therefore of which remedies can work. The reweighting methods illustrate
this. Increasing the weights of the shock region for a Burgers problem \cite{mcclenny2023sapinn} and decreasing them for relativistic Riemann problems \cite{ferrersanchez2024gapinn} have
both been reported to improve the numerical results. Since opposite strategies are reported to work, and no analysis predicts which one should, the role of reweighting remains unclear.

From a theoretical standpoint, error estimates for PINNs rely on the regularity of the solution, which a discontinuity violates,
and this motivated weak formulations \cite{deryck2024wpinn}. Wang et al.\ showed that for Hamilton-Jacobi-Bellman
equations the $L^2$ residual loss is not a stable measure of the error, while $L^p$ losses with large $p$ are
\cite{wang2022l2suitable}. Closest to the present work, Chaumet and Giesselmann \cite{chaumet2022} showed for the inviscid Burgers equation that the $L^2$ norm of the residual of a smoothed shock of width $\varepsilon$ grows at least like $\varepsilon^{-1/2}$, 
so that sharpening the approximation increases the loss; Wang and Yang obtained the same scaling for general smooth approximations and avoided it with an integral formulation \cite{wang2026cipinn}.
One question remains open:
  for a \emph{viscous} problem, the exact solution has zero residual, so the minimizer of the $L^2$ loss is the correct, sharp shock. Why do PINNs nevertheless converge to smeared shocks?
 
This paper answers this question for the squared ($L^2$) residual loss and draws the consequences for shock
capturing with PINNs. Our contributions are:
\begin{enumerate}

  \item \textbf{Residual energy of a smeared shock.} For a traveling viscous shock of any conservation law, we
   compute the $L^2$ residual energy as a function of the width and the shape of the shock
   (Section~\ref{sec:residual}). For a shock with the exact shape but a different width, the energy vanishes at
   the viscous width $\ell^*$, peaks at $3\ell^*$ and decreases for wider shocks, so a shock wider than $3\ell^*$
   lowers the loss by widening. For other shapes, there is such a peak only if the shape is close enough to the
   exact one ($\rho_{\rm s}>\sqrt3/2$); otherwise the energy decreases as the shock widens, whatever its width. This extends the inviscid results of \cite{chaumet2022,wang2026cipinn}
   to viscous shocks.
  \item \textbf{Shape before width in trained PINNs.} We measure the width and the shape of the shocks of $60$
   trained networks, on Burgers' equation and on a two-dimensional Riemann problem for the Euler equations. With the
   $L^2$ loss, the shock becomes sharp only after its shape has become close to the exact one, and most Burgers
   networks never reach this shape. In the Euler problem, where the shocks are present in the initial data, the
   networks obtain the shape early, but the shocks stay on the wide side of the barrier.
  \item \textbf{A change of norm.} For a shock with the exact shape, the absolute residual has no barrier which means that its
   energy increases with the width (Section~\ref{sec:residual}), as known from $L^1$ residual minimization with
   finite elements \cite{guermond2004}. Huber losses, which behave like the absolute residual for large residuals,
   have been applied to PINN residuals \cite{jing2025huber}. In training, most Huber shocks reach the exact shape
   and become sharp.
\end{enumerate}
These results are confirmed numerically by evaluating $\rho_{\rm s}$ and $E_2$ for other shock shapes in Appendix~\ref{app:shapes} (Table~\ref{tab:shapes}), and by training experiments on Burgers' equation with symmetric and asymmetric initial data at
$\nu = 5\times 10^{-4}$, and on the two-dimensional Euler equations in Section~\ref{sec:experiments}.

The paper is organized as follows. Section~\ref{sec:residual} derives the $L^2$ residual energy of a smeared
shock as a function of its width and shape, and its $L^1$ counterpart for the exact shape.
Section~\ref{sec:pinns} recalls the PINN formulation.
Section~\ref{sec:experiments} presents the numerical experiments that test the results of
Section~\ref{sec:residual}, and Section~\ref{sec:discussion} draws conclusions and discusses the limitations and future work.

\section{Residual energy of a shock of given width}
\label{sec:residual}

Consider a system of $m$ conservation laws in $d$ space dimensions ($d\in\{1,2,3\}$),
\begin{equation}
    \partial_t U + \nabla \cdot F(U) = \nu \Delta U, \qquad (x,t) \in \Omega \times [0,T],
    \label{eq:claw}
\end{equation}
where $U(x,t)\in\mathbb{R}^m$ is the vector of conserved variables, $F = (F_1,\dots,F_d)$ the flux,
$\nabla\!\cdot F(U)=\sum_{j=1}^d\partial_{x_j}F_j(U)$, and $\nu>0$ the viscosity, together with initial and
boundary conditions. For $\nu=0$ the system is hyperbolic and its solutions develop discontinuities; for small
$\nu>0$ the solution remains smooth, and these discontinuities are replaced by thin viscous shock layers.

Throughout this study, $U$ denotes the exact solution and $V$ any approximation of it. The residual of $V$ and its
$L^2$ and $L^1$ functionals are
\begin{equation}
    r[V]=\frac{\partial V}{\partial t} + \nabla \cdot F(V) - \nu \Delta V ,
    \label{eq:residual}
\end{equation}
\begin{equation}
    \mathcal{L}_{2}(V)=\frac{1}{|\Omega|\,T}\int_0^T\!\!\int_\Omega\big|r[V](x,t)\big|^2\,dx\,dt ,
    \label{eq:residual_L2}
\end{equation}
\begin{equation}
    \mathcal{L}_{1}(V)=\frac{1}{|\Omega|\,T}\int_0^T\!\!\int_\Omega\big|r[V](x,t)\big|\,dx\,dt ,
    \label{eq:residual_L1}
\end{equation}
where $|\cdot|$ is the Euclidean norm in $\mathbb{R}^m$. The results of this section are statements about
$\mathcal{L}_2$ and $\mathcal{L}_1$: they hold for any approximation $V$, independently of how it is computed. The
connection with the loss of physics-informed neural networks is made in Section~\ref{sec:pinns}. Away from a shock, a
smooth approximation can have a small residual; we study how much a shock contributes to $\mathcal{L}_2$ and
$\mathcal{L}_1$, and how this contribution depends on the width of the shock.

\subsection{Smeared shocks}
\label{sec:smeared}
Let $n$ be the unit normal to the shock front, pointing from the side of the state $U_L$ to the side of the state
$U_R$, and $X(t)$ the position of the front along $n$, with normal speed $s(t)=\dot X(t)$. The front is the set
$\Gamma(t)=\{x : x\cdot n=X(t)\}$; we write $|\Gamma|$ for its size ($|\Gamma|=1$ in one dimension, its length in
2D). We consider approximations of the form
\begin{equation}
  V(x,t)=\Phi(z),\qquad z=\frac{\xi}{\ell},\qquad \xi=x\cdot n-X(t),
  \label{eq:profile}
\end{equation}
where $\xi$ is the signed distance to the front ($\xi<0$ on the $U_L$ side), $\ell>0$ is the \emph{width} and
$\Phi:\mathbb{R}\to\mathbb{R}^m$ the \emph{shape} of the transition: $\Phi$ passes from $U_L$ to $U_R$ in a steep
but smooth transition (precisely, $\Phi(z)\to U_L$ as $z\to-\infty$, $\Phi(z)\to U_R$ as
$z\to+\infty$, and $\Phi'$, $\Phi''\to0$).  This description of a shock as a traveling profile of a given shape and
width is classical, see \cite{whitham1974,smoller1994,dafermos2016}.

\begin{figure}[t]
  \centering
  \includegraphics[width=0.7\textwidth]{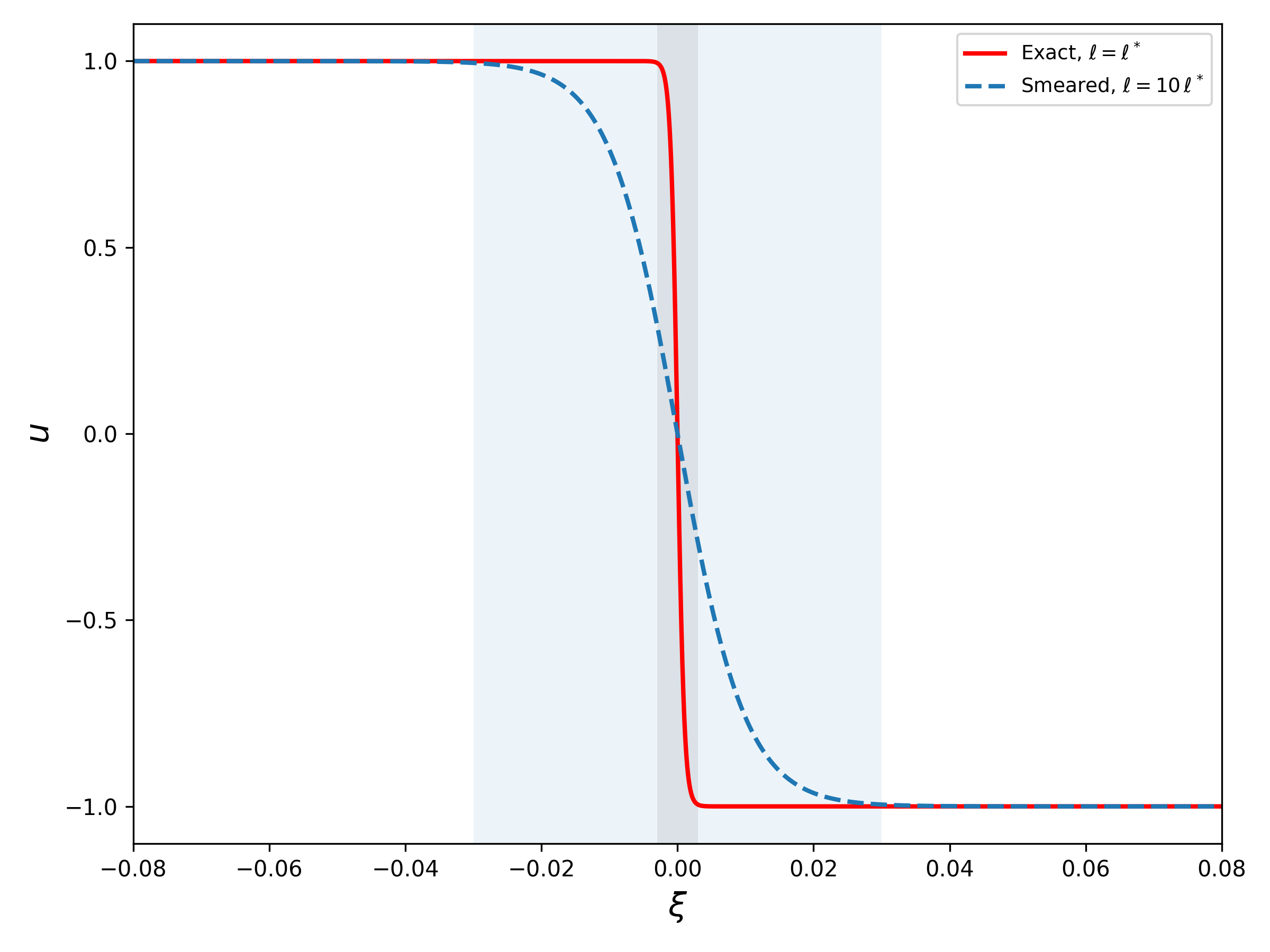}
  \caption{Exact viscous shock of Burgers' equation ($u_L=1$, $u_R=-1$, $\nu=5\times10^{-4}$, $\ell^*=10^{-3}$)
  and a smeared shock of the same shape with width $\ell=10\ell^*$. Shaded: the intervals $|\xi|<3\ell$.}
  \label{fig:profiles}
\end{figure}

The exact viscous shock is of this form, with a shape and a width $\ell^*$ fixed by the viscosity
\cite{smoller1994}. A smeared shock keeps the shape $\Phi$ and replaces $\ell^*$ by a larger width $\ell$ (see
Figure~\ref{fig:profiles}). Smeared shocks are what PINNs typically predict
\cite{liu2024pinnswe,ferrersanchez2024gapinn,abbasi2025shockreview,wassing2025transonic,wang2026cipinn}.

We assume that the shock is thin: $\ell\ll L$, where $L$ is the length over which the
flow next to the shock changes. Over a few widths, the front is then flat and $U_L$, $U_R$ are constant; they are
the states just behind and ahead of the shock, and $z\to\pm\infty$ means a few widths from the front. The results
below are exact for a flat shock between constant states, and hold to leading order in $\ell/L$ otherwise.

\subsection{Residual of a traveling shock}
\label{sec:travelling}
Consider
\begin{equation}
  G(z)=F_n(\Phi(z))-s\,\Phi(z)-c,\qquad F_n=\sum_{j=1}^d n_jF_j ,
  \label{eq:G}
\end{equation}
where $c$ is a constant. $G$ combines the flux across the front, $F_n$, with the motion of the front, $s\Phi$. It
is the difference between the flux through the moving front and its value far from it. Far from the front,
$G(-\infty)=F_n(U_L)-sU_L-c$ and $G(+\infty)=F_n(U_R)-sU_R-c$. A single constant $c$ makes both vanish if and
only if
\[
  F_n(U_R)-F_n(U_L)=s\,(U_R-U_L),
\]
which is the Rankine--Hugoniot condition \cite{leveque2002fvm}, which we assume in this study. $G$ appears in the classical equation of viscous shock profiles, see \cite{whitham1974,smoller1994,dafermos2016}.

\begin{lemma}\label{lem:residual}
With the width $\ell$ independent of time $t$, the residual of the profile \eqref{eq:profile} is
\begin{equation}
  r=\frac{G'(z)}{\ell}-\frac{\nu}{\ell^2}\,\Phi''(z),
  \label{eq:r_general}
\end{equation}
the sum of a convective part $G'$ and a viscous part $\Phi''$.
\end{lemma}

\begin{proof}
Since $V$ depends on $(x,t)$ only through $z$, and $\partial z/\partial t=-s/\ell$,
$\partial z/\partial x_j=n_j/\ell$, the chain rule gives
\begin{equation}
  \frac{\partial V}{\partial t}=-\frac{s}{\ell}\,\Phi',\qquad \nabla\!\cdot F(V)=\frac1\ell\,\frac{d}{dz}F_n(\Phi),\qquad
  \Delta V=\frac1{\ell^2}\,\Phi''.
  \label{eq:chain}
\end{equation}
The derivatives in $z$ are taken at fixed $t$, where $s(t)$ is a constant, so the first two terms combine into
\[
  \frac1\ell\frac{d}{dz}\big(F_n(\Phi)-s\Phi\big)=\frac1\ell G'.
\]
Substituting into \eqref{eq:residual} gives \eqref{eq:r_general}.
\end{proof}
We call
\begin{equation}
  E_2(\ell)=\int_{-\infty}^{\infty}|r|^2\,d\xi, \qquad E_1(\ell)=\int_{-\infty}^{\infty}|r|\,d\xi
  \label{eq:E2E1_def}
\end{equation}
the $L^2$ and $L^1$ \emph{residual energies} of the shock: the squared and the absolute residual integrated across
the front. For a given shape $\Phi$, which fixes $U_L$, $U_R$ and $s$, and a given viscosity $\nu$, $E_2$ and $E_1$
depend only on the width $\ell$; in particular, they do not depend on the position $X(t)$ of the front. By
\eqref{eq:residual_L2}, a front $\Gamma(t)$ contributes
\begin{equation}
  \frac{1}{|\Omega|\,T}\int_0^T|\Gamma(t)|\,E_2(\ell)dt
  \label{eq:loss2_shock}
\end{equation}
to $\mathcal{L}_2$, which therefore inherits the dependence of $E_2$ on the width; likewise, by
\eqref{eq:residual_L1}, it contributes
\begin{equation}
  \frac{1}{|\Omega|\,T}\int_0^T|\Gamma(t)|\,E_1(\ell)\,dt
  \label{eq:loss1_shock}
\end{equation}
to $\mathcal{L}_1$, which inherits the dependence of $E_1$ on the width. Notice that a width that depends on time adds terms to the residual that are small for the analysis conducted in this study (for the Euler networks, they move the maximum of $E_2$ to about $3$--$4\ell^*$), see Appendix~\ref{app:time}.

\subsection{The $L^2$ and $L^1$ residuals of smeared viscous shocks}
\label{sec:L2}
The main result of this section is the $L^2$ residual energy of a smeared shock. We give its $L^1$ counterpart
alongside, for two reasons: both come from the same residual, so comparing them shows that the reward for smearing
comes from squaring the residual; and the $L^1$ norm is the basis of the change of norm in Section~\ref{sec:experiments}.

\begin{proposition}\label{prop:stretched}
Let $\Phi$ be the shape of the exact viscous shock, of width $\ell^*$, and let $V=\Phi(\xi/\ell)$ be the smeared
shock of width $\ell$. Then
\begin{equation}
  E_2(\ell)=\frac{A}{\ell}\left(1-\frac{\ell^*}{\ell}\right)^2,\qquad
  E_1(\ell)=A_1\Big|1-\frac{\ell^*}{\ell}\Big|,
  \label{eq:E2E1_main}
\end{equation}
with $A=\int_{-\infty}^{\infty}|G'(z)|^2\,dz$ and $A_1=\int_{-\infty}^{\infty}|G'(z)|\,dz$.

$E_2$ vanishes at $\ell=\ell^*$, increases on $(\ell^*,3\ell^*)$, reaches its maximum $\frac{4A}{27\ell^*}$ at
$\ell=3\ell^*$, and decreases for $\ell>3\ell^*$, with $E_2\approx \frac{A}{\ell}$ for $\ell\gg\ell^*$. $E_1$
vanishes at $\ell^*$ and increases as $\ell$ moves away from $\ell^*$ on either side; for $\ell>\ell^*$ it
increases monotonically towards $A_1$.
\end{proposition}

\begin{proof}
The exact shock $U=\Phi(\xi/\ell^*)$ has zero residual. By equation
\eqref{eq:r_general} with $\ell=\ell^*$, its shape satisfies
\begin{equation}
  \nu\,\Phi''(z)=\ell^*\,G'(z)\qquad\text{for every } z\in\mathbb{R}.
  \label{eq:profile_ode}
\end{equation}
This is a property of the function $\Phi$ of one variable so it holds for every $z$, whatever the relation between
$z$ and $(x,t)$.

The smeared shock $V=\Phi(\xi/\ell)$ uses the same function $\Phi$, with
$z=\xi/\ell$. By equation \eqref{eq:r_general}, its residual is $$r=\frac{G'(z)}{\ell} - \frac{\nu\Phi''(z)}{\ell^2}.$$ Replacing
$\nu\Phi''(z)$ by $\ell^*G'(z)$, from \eqref{eq:profile_ode}, gives
\[
  r=\frac{G'}{\ell}-\frac{\ell^*}{\ell^2}\,G'=\frac{G'}{\ell}\Big(1-\frac{\ell^*}{\ell}\Big).
\]

Both energies follow from this residual, with $d\xi=\ell\,dz$. Integrating $|r|^2$
gives the expression of $E_2$ in equation \eqref{eq:E2E1_main}. Its derivative is
\begin{equation}
  \frac{dE_2}{d\ell}=\frac{A}{\ell^2}\Big(1-\frac{\ell^*}{\ell}\Big)\Big(\frac{3\ell^*}{\ell}-1\Big),
  \label{eq:dE2}
\end{equation}
which is positive on $]\ell^*,3\ell^*[$ and negative for $\ell>3\ell^*$. Integrating $|r|$ gives the expression of
$E_1$, since the factor $\frac{1}{\ell}$ in $r$ cancels the factor $\ell$ in $d\xi$; the factor $|1-\frac{\ell^*}{\ell}|$ is zero at
$\ell^*$, decreases on $]0,\ell^*[$ and increases on $]\ell^*,\infty[$.
\end{proof}

\begin{remark}[Burgers' equation] \label{remark:burgers}
Burgers' equation is \eqref{eq:claw} with $m=d=1$ and $F(u)=\frac{u^2}{2}$:
\begin{equation}
  u_t + \big(\tfrac12u^2\big)_x = \nu\,u_{xx}.
  \label{eq:burgers}
\end{equation}
Then $s=(u_L+u_R)/2$ and $G=\frac12(\Phi-u_L)(\Phi-u_R)$. With $\Delta=u_L-u_R>0$, the exact shape and width are
$\Phi(z)=s-\frac{\Delta}{2}\tanh z$ and $\ell^*=\frac{4\nu}{\Delta}$, and $A=\frac{\Delta^4}{60}$, $A_1=\frac{\Delta^2}{4}$
(see Appendix~\ref{app:shapes}). Figure~\ref{fig:profiles} and the values below use $u_L=1$, $u_R=-1$.
\end{remark}

\begin{figure}[t]
  \centering
  \includegraphics[width=0.7\textwidth]{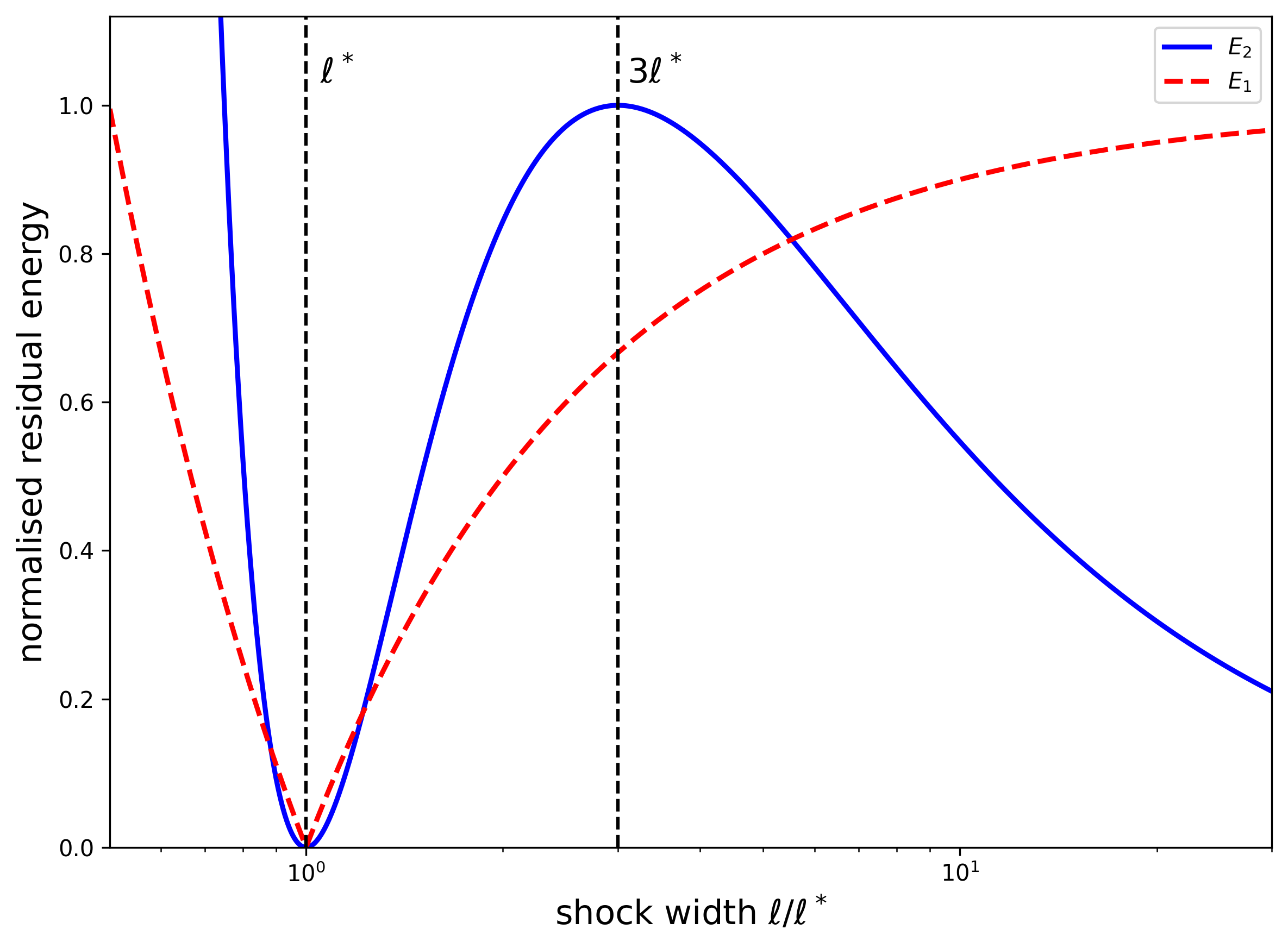}
  \caption{Residual energies of a smeared shock as functions of the width ratio $\ell/\ell^*$, from
  \eqref{eq:E2E1_main}: $E_2/E_2^{\max}=\frac{27}{4}\frac{\ell^*}{\ell}\big(1-\frac{\ell^*}{\ell}\big)^2$ and
  $E_1/E_1(\infty)=\big|1-\frac{\ell^*}{\ell}\big|$, with $E_1(\infty)=A_1$. In these variables the curves do not
  depend on the conservation law, the states or the viscosity. Dotted lines: $\ell=\ell^*$ and $\ell=3\ell^*$.}
  \label{fig:residual_energy}
\end{figure}

The $L^2$ residual energy rewards smearing (Figure~\ref{fig:residual_energy}). It has a maximum at $3\ell^*$, which acts as a barrier: a shock narrower than $3\ell^*$ lowers $E_2$ by
sharpening towards the exact shock, a wider one by widening even further.
For the Burgers shock of Figure~\ref{fig:profiles} ($A=\frac{4}{15}$, $\ell^*=10^{-3}$), $E_2$ is $39.5$ at
$3\ell^*$, $21.6$ at $10\ell^*$ and $6.3$ at $40\ell^*$. This extends to viscous shocks the inviscid results of
\cite{chaumet2022,wang2026cipinn}, in which the $L^2$ norm of the residual of a smoothed discontinuity grows as its
width decreases.

For PINNs, this gives a mechanism for smeared shocks: a network that predicts  a shock wider than $3\ell^*$, for instance
because it cannot yet resolve $\ell^*$, is driven by the $L^2$ loss towards wider shocks. This concerns changes of the width alone and does not show that
training follows this path; in Appendix~\ref{app:frozen}, we show that optimizers follow this path: shocks wider than $3\ell^*$ widen and narrower ones (with width less than $3\ell^*$) sharpen. We argue in
Section~\ref{sec:experiments} that this is a cause of the smearing reported for PINNs, and test it there.

Unlike $E_2$, the $L^1$ residual energy $E_1$ increases as the width moves away from $\ell^*$ on either side: it has no barrier and does not reward smearing (see
Figure~\ref{fig:residual_energy}). This is the property known from $L^1$ residual minimization with finite elements numerical methods
\cite{guermond2004}. The two norms differ because the residual has size $1/\ell$ over a width $\ell$, squaring
it leaves a factor $1/\ell$ in $E_2$, which makes wide shocks cheap, while in $E_1$ the width cancels. For Burgers'
equation, $A_1=\frac{(u_L-u_R)^2}{4}$. 

For the $p$th power of the residual, $1<p<\infty$, the barrier is at $\frac{2p-1}{p-1}\ell^*$, which moves to
infinity as $p\to1$ see Appendix \ref{app:lp_huber}. The Huber loss \eqref{eq:huber} also keeps a barrier, since it is quadratic where the residual is small, for the Burgers shock and
the threshold $c=0.1$ of Section~\ref{sec:experiments} it lies at about $53\ell^*$, details are in Appendix~\ref{app:lp_huber}.

\subsection{General shock profiles}
\label{sec:general}
Proposition~\ref{prop:stretched} assumes that the smeared shock keeps the exact shape; we now let the shape be
arbitrary, as for the output of a neural network.

\begin{proposition}\label{prop:E2_general}
Let $V$ be an approximation \eqref{eq:profile} with any shape $\Phi$. Then
\begin{equation}
  E_2(\ell)=\frac{A}{\ell}-\frac{2\nu B}{\ell^2}+\frac{\nu^2C}{\ell^3},
  \qquad A=\int|G'|^2dz,\quad B=\int G'\!\cdot\Phi''dz,\quad C=\int|\Phi''|^2dz ,
  \label{eq:E2_general}
\end{equation}
where $A$, $B$, $C$ depend on the shape and the states but not on $\ell$.
\end{proposition}

\begin{proof}
Expand $|r|^2$ in \eqref{eq:r_general} and integrate across the front with $d\xi=\ell\,dz$.
\end{proof}

For the exact shape, \eqref{eq:profile_ode} gives $B=(\ell^*/\nu)A$ and $C=(\ell^*/\nu)^2A$, and
\eqref{eq:E2_general} reduces to \eqref{eq:E2E1_main}. For a shape with $A>0$ and $C>0$, we measure how close it is to the
exact one, independently of its width,  by
\begin{equation}
  \rho_{\rm s}=\frac{B}{\sqrt{AC}} .
  \label{eq:rho_s}
\end{equation}
Here $A$ and $C$ are the squared $L^2$ norms of $G'$ and $\Phi''$, and $B$ is their inner product:
$$
  A=\|G'\|_{L^2}^2,\qquad C=\|\Phi''\|_{L^2}^2,\qquad B=\langle G',\Phi''\rangle_{L^2}.
$$
By the Cauchy--Schwarz inequality
$$
B \le \sqrt{AC},
$$
which means $\rho_{\rm s}\le1$, with equality if and only if $G'$ and $\Phi''$ are proportional ($G'=\lambda\Phi''$ with a positive factor $\lambda$): $\rho_{\rm s}$ measures how close the two functions are to being proportional. 

In the residual \eqref{eq:r_general}, the width $\ell$
changes the size of the convective part $G'/\ell$ and of the viscous part $\nu\Phi''/\ell^2$, but not their
directions. The viscous part can therefore cancel the convective part completely, at some width, only if $G'$
and $\Phi''$ are proportional, $G'=\lambda\Phi''$ with $\lambda>0$, that is, $\rho_{\rm s}=1$. This is the case for
the exact shape, by \eqref{eq:profile_ode}, where the cancellation occurs at $\ell=\ell^*$. 

For any other shape
$\rho_{\rm s}<1$, no width cancels the residual completely, and the smaller $\rho_{\rm s}$, the less of it can be
cancelled. Whether $E_2$ has a barrier depends on the shape only through $\rho_{\rm s}$.

\begin{proposition}\label{prop:general}
For any shape with $A>0$ and $C>0$, $\rho_{\rm s}\le1$, with equality if and only if $G'$ and $\Phi''$ are proportional with a positive factor,
that is, if the shape is the exact one or a smeared one. If $\rho_{\rm s}>\sqrt3/2$, $E_2$ has a local
minimum at $\ell_-$ and, at a larger width, a local maximum at $\ell_+$, with
\begin{equation}
  \ell_{\pm}=\ell_b\Big(2\rho_{\rm s}\pm\sqrt{4\rho_{\rm s}^2-3}\Big),\qquad \ell_b=\nu\sqrt{C/A};
  \label{eq:stationary_widths}
\end{equation}
otherwise $E_2$ decreases with $\ell$ for all $\ell>0$. In both
cases $E_2\approx A/\ell$ decreases for $\ell\gg\ell_b$.
\end{proposition}

\begin{proof}
$\rho_{\rm s}\le1$ is the Cauchy--Schwarz inequality $B\le\sqrt{AC}$ for the inner product
$\int f\cdot g\,dz$, with equality if and only if $G'=\lambda\Phi''$, $\lambda>0$; by \eqref{eq:r_general} this is
the condition for zero residual at the width $\ell=\nu/\lambda$. With $q=1/\ell$,
$$
\frac{dE_2}{dq}=A-4\nu Bq+3\nu^2Cq^2,
$$
which has two positive roots if and only if $B>0$ and $16B^2>12AC$, that is,
$\rho_{\rm s}>\sqrt3/2$; the smaller root in $q$ is the maximum. The roots are
$q=\big(2B\mp\sqrt{4B^2-3AC}\big)/(3\nu C)$, and $\ell=1/q$ gives \eqref{eq:stationary_widths}. Otherwise $dE_2/dq>0$ for all $q>0$, since
$dE_2/dq=A>0$ at $q=0$. For large $\ell$, since $|B|\le\sqrt{AC}$, the second and third terms of equation
\eqref{eq:E2_general} are smaller than the first by factors of order $\ell_b/\ell$.
\end{proof}

For the exact shape, $\rho_{\rm s}=1$ and $\ell_b=\ell^*$, so $\ell_-=\ell^*$ and $\ell_+=3\ell^*$, as in
Proposition~\ref{prop:stretched}. For other shapes the barrier is at $\ell_+$, not at $3\ell^*$; in Section~\ref{sec:experiments}, $3\ell^*$ is used only as a common threshold for a sharp shock.
\section{Physics-informed neural networks}
\label{sec:pinns}

We consider \eqref{eq:claw} with initial and boundary conditions
\begin{equation}
\begin{cases}
  \partial_t U + \nabla\!\cdot F(U) = \nu\Delta U, & x\in\Omega,\ t\in(0,T],\\
  U(x,0) = U_0(x), & x\in\Omega,\\
  \mathcal{B}[U] = 0, & x\in\partial\Omega,\ t\in(0,T],
\end{cases}
\label{eq:ibvp}
\end{equation}
where $\mathcal{B}$ is a boundary operator (Dirichlet, Neumann or mixed). Physics-informed neural networks
(PINNs) \cite{raissi2019pinn} approximate the solution by a neural network $U_\theta(x,t)$ with parameters
$\theta$, trained to minimize
\[
  \mathcal{L}(\theta) = \omega_{\rm PDE}\,\mathcal{L}_{\rm PDE}(\theta) + \omega_{\rm IC}\,\mathcal{L}_{\rm IC}(\theta)
  + \omega_{\rm BC}\,\mathcal{L}_{\rm BC}(\theta),
\]
where
\begin{align*}
  \mathcal{L}_{\rm PDE}(\theta) &= \frac{1}{N}\sum_{i=1}^{N}\big|r[U_\theta](x_i,t_i)\big|^2,\\
  \mathcal{L}_{\rm IC}(\theta) &= \frac{1}{N_{\rm IC}}\sum_{k=1}^{N_{\rm IC}}\big|U_\theta(x_k,0)-U_0(x_k)\big|^2,\qquad
  \mathcal{L}_{\rm BC}(\theta) = \frac{1}{N_{\rm BC}}\sum_{j=1}^{N_{\rm BC}}\big|\mathcal{B}[U_\theta](x_j,t_j)\big|^2 .
\end{align*}
Here $\{(x_i,t_i)\}$ are collocation points in $\Omega\times(0,T]$, $\{x_k\}$ points of $\Omega$ and
$\{(x_j,t_j)\}$ points of $\partial\Omega\times(0,T]$, and $r[U_\theta]$ is the residual \eqref{eq:residual} of
the network, computed by automatic differentiation \cite{baydin2018autodiff}. $\mathcal{L}_{\rm PDE}$, which we call the
\emph{$L^2$ residual loss}, measures how far $U_\theta$ is from satisfying the PDE, $\mathcal{L}_{\rm IC}$ and
$\mathcal{L}_{\rm BC}$ measure the mismatch with the initial and boundary conditions. The coefficients
$\omega_{\rm PDE}$, $\omega_{\rm IC}$, $\omega_{\rm BC}$ balance the three terms.

For uniformly distributed collocation points,
$\mathcal{L}_{\rm PDE}$ is an estimate of the functional \eqref{eq:residual_L2},
$\mathcal{L}_{\rm PDE}(\theta)\approx\mathcal{L}_2(U_\theta)$. Our analysis is carried out on $\mathcal{L}_2$ rather than on the sum $\mathcal{L}_{\rm PDE}$; the integral does
not depend on the particular sample of collocation points.
The results of Section~\ref{sec:residual} therefore apply to the PINN loss, and beyond three times the viscous width,
widening the shock lowers the loss. This is consistent with the smeared shocks reported for PINNs trained with
the $L^2$ loss \cite{Fuks_2020,mao2020highspeed,abbasi2025shockreview}; whether trained networks behave as
predicted is tested in Section \ref{sec:experiments}.

\section{Numerical experiments}
\label{sec:experiments}
To test the results of Section~\ref{sec:residual}, we conduct two numerical experiments,  Burgers' equation, with a shock moving at constant speed and an accelerating shock, and the two-dimensional Euler equations, with the initial data of configuration~$4$ of Lax and Liu \cite{lax1998riemann}, in which four shocks interact.

We use a fully connected network, with $6$ hidden layers of $20$ neurons and $\tanh$ activations; the weights are
initialized with the Xavier uniform distribution \cite{glorot2010xavier} and the biases with zero. Its inputs are
$(x,t)$ and its output $u_\theta$ for Burgers' equation, and its inputs are $(x,y,t)$ and its outputs
$(\rho,p,u,v)$ for the Euler equations. In both cases we use $N=10^4$ collocation points drawn uniformly at random,
fixed during training, in $[-1,1]\times[0,1]$ for Burgers' equation and in $[0,1]^2\times[0,0.25]$ for the Euler
equations. For Burgers' equation, we use $50$ equally spaced initial points and $25$ equally spaced boundary points
on each side; the initial and boundary errors are averaged together over the $100$ data points with coefficient
$0.6$, which corresponds to $\omega_{\rm IC}=\omega_{\rm BC}=0.3$ in the loss of Section~\ref{sec:pinns}, and
$\omega_{\rm PDE}=0.4$. For the
Euler equations, we use $1000$ initial points and $1000$ boundary points ($250$ on each side), drawn uniformly at
random; the initial and boundary errors, averaged over the four outputs, are averaged together with coefficient
$0.7$, which corresponds to $\omega_{\rm IC}=\omega_{\rm BC}=0.35$, and $\omega_{\rm PDE}=0.3$. The loss is
minimized by $1000$ steps of Adam \cite{kingma2015adam} with learning rate $10^{-3}$, followed by L-BFGS
\cite{liu1989lbfgs} with at most $10^4$ iterations for Burgers' equation and $3\times10^4$ for the Euler equations,
in single precision. 

We compare two PDE losses: the $L^2$ residual loss $\mathcal{L}_{\rm PDE}$, and the Huber loss
\cite{huber1964robust}, in which $|r|^2$ is replaced by
\begin{equation}
  h_c(r)=\begin{cases} r^2, & |r|\le c,\\ 2c\,|r|-c^2, & |r|>c,\end{cases}\qquad c=0.1 ,
  \label{eq:huber}
\end{equation}
where, for the Euler equations, $|r|$ is the Euclidean norm of the residual of the four equations. To assess
robustness, each configuration (two initial conditions and two losses for Burgers' equation, two losses for the
Euler equations) is trained with $10$ random seeds ($1$--$9$ and $42$); the seed fixes the initialization and the
collocation points, which gives $60$ trained networks. In what follows, a \emph{network} is one of these $60$ trained networks.
\subsection{Burgers' equation: moving shocks}
\label{sec:exp_setup}
We first assess the results of Section~\ref{sec:residual} by solving Burgers' equation \eqref{eq:burgers} for $x\in[-1,1]$, $t\in[0,1]$, with
$\nu=5\times10^{-4}$ and two initial conditions:
\begin{align}
  \text{symmetric:}  &\quad u_0(x) = -\sin(\pi x) + 0.5, \label{eq:ic_sym}\\
  \text{asymmetric:} &\quad u_0(x) = -\sin(\pi x)\,(1+a\,x) + 0.5,\qquad a=0.8. \label{eq:ic_asym}
\end{align}
In both cases a single moving shock forms. In the symmetric case $u_0-0.5$ is odd; the shock forms at $t=1/\pi\approx0.32$
and moves at the constant speed $0.5$. In the asymmetric case, the shock forms at $t\approx0.29$ and accelerates, its
speed growing from about $0.09$ at $t=0.35$ to $0.19$ at $t=1$. The reference solution is computed with the
Cole--Hopf transformation \cite{Hopf1950ThePD}, with $u_0$ extended by $0.5$ outside $[-1,1]$, by numerical
quadrature of the exact integral representation. The boundary values at $x=\pm1$ are taken from the reference
solution. By the maximum principle, the jump across the shock is at most $\max u_0-\min u_0$, which is $2$ for
\eqref{eq:ic_sym} and $2.07$ for \eqref{eq:ic_asym}, by Remark~\ref{remark:burgers}, the exact shock has a width
$\ell^*=4\nu/\Delta\ge0.97\times10^{-3}$, on a domain of length $2$.

\paragraph{Measured quantities.} We measure the width and the shape of the shock of each trained network, its
position, and its error. To measure the width, we use that a profile
$u=s-\frac{\Delta}{2}\tanh\big((x-X)/\ell\big)$ has maximum slope $\Delta/(2\ell)$, and define
\begin{equation}
  \ell(t)=\frac{\Delta(t)}{2\max_x|\partial_x u_\theta(x,t)|},
  \label{eq:width_measure}
\end{equation}
where $\Delta(t)$ is the jump of the reference solution, read at a distance $0.023$ on either side of its shock,
and the maximum slope of the network is computed by automatic differentiation \cite{baydin2018autodiff}, on $20\,001$
equally spaced points in $[-1,1]$ and then on $20\,001$ points within $0.01$ of the steepest one (spacing $10^{-6}$). For a $\tanh$ profile \eqref{eq:width_measure} is exactly its width; for other shapes it
measures the steepness of the shock in the same units. We report $\ell/\ell^*$ with $\ell^*=4\nu/\Delta(t)$, at
$t=0.5$ and $t=0.7$, that is, after the shock has formed. 

To measure the shape, we compute $\rho_{\rm s}$ \eqref{eq:rho_s} from the profile $u_\theta(\cdot,t)$ of the
network itself. For Burgers' equation $G'=(\Phi-s)\Phi'$, so we take $(u_\theta-s)\,\partial_xu_\theta$ in place
of $G'$ and $\partial_x^2u_\theta$ in place of $\Phi''$. The integrals are computed over $|x-x_\theta(t)|\le\min(10\ell,0.5)$,
where $x_\theta(t)$ is the steepest point of the network, and $s$ is the mean of $u_\theta$ at the two ends of this
interval. Since $\rho_{\rm s}$ does not change when $x$ is rescaled, no fitting of a width is needed. With $5\ell$ and
$20\ell$ in place of $10\ell$, the values of the trained networks change by at most $0.13$.

Both quantities (the width and shape) are also recorded during training, every
$50$ steps of Adam and every $50$ evaluations of the loss by L-BFGS, we count both as optimizer iterations in the
figures.

The position error is $|x_\theta(t)-x_s(t)|$, where $x_s(t)$ is the steepest point of the reference solution.
Finally, the error is measured against the reference solution on a uniform grid of $512\times201$ points in
$[-1,1]\times[0,1]$, by the root mean square error (RMSE).

\subsubsection{Results}
\label{sec:exp_burgers}

We first compare the width and the shape of the trained shocks against the exact shock width and shape, to test
the results of Section~\ref{sec:residual}, and then turn to the errors.

To compare the networks with Section~\ref{sec:residual}, we use two thresholds, applied to the shock of a
network at a fixed time $t$. The shock has a \emph{high $\rho_{\rm s}$} when $\rho_{\rm s}>\sqrt3/2$, then $E_2$
has a barrier (Proposition~\ref{prop:general}); otherwise $E_2$ decreases at every width. The shock is
\emph{sharp} when $\ell<3\ell^*$, the position of the barrier for the exact shape
(Proposition~\ref{prop:stretched}). For the Huber loss networks, both thresholds are used only as measures of the shape and the width; they refer to $E_2$, not to the Huber loss.

\begin{figure}[h!]
  \centering
  \begin{subfigure}{0.49\textwidth}
    \centering
    \includegraphics[width=\textwidth]{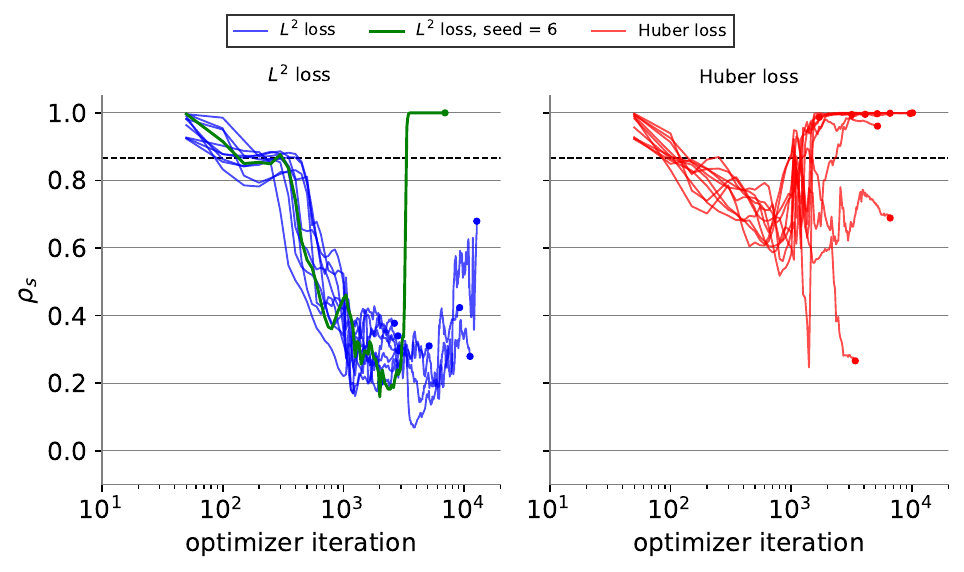}
    \caption{Symmetric case, $t=0.5$}
    \label{fig:rho_sym_t05}
  \end{subfigure}\hfill
  \begin{subfigure}{0.49\textwidth}
    \centering
    \includegraphics[width=\textwidth]{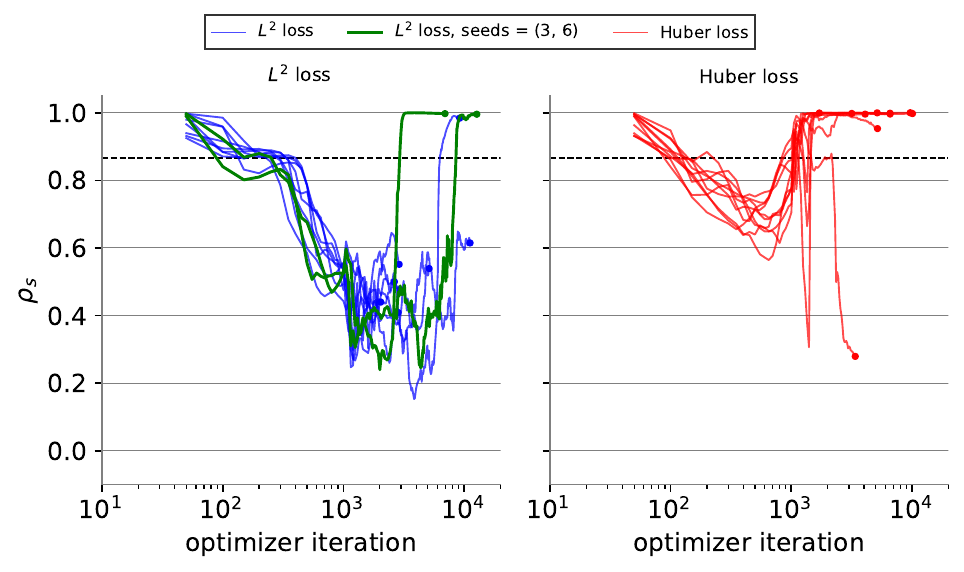}
    \caption{Symmetric case, $t=0.7$}
    \label{fig:rho_sym_t07}
  \end{subfigure}

  \medskip
  \begin{subfigure}{0.49\textwidth}
    \centering
    \includegraphics[width=\textwidth]{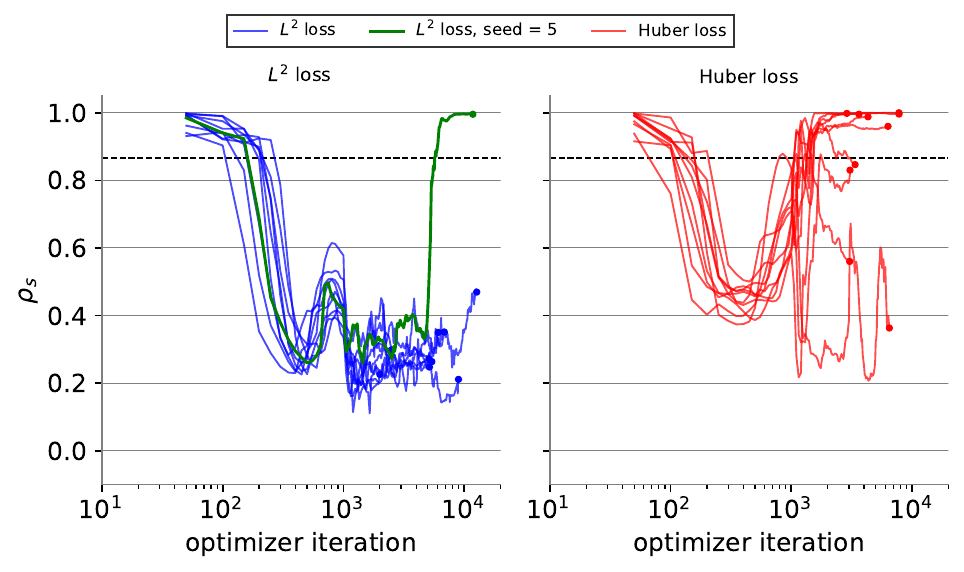}
    \caption{Asymmetric case, $t=0.5$}
    \label{fig:rho_asym_t05}
  \end{subfigure}\hfill
  \begin{subfigure}{0.49\textwidth}
    \centering
    \includegraphics[width=\textwidth]{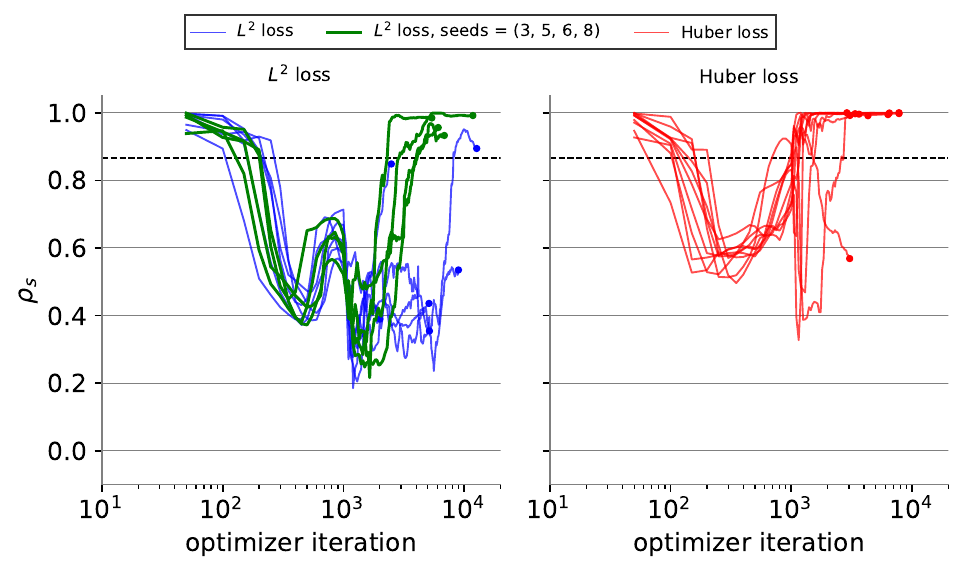}
    \caption{Asymmetric case, $t=0.7$}
    \label{fig:rho_asym_t07}
  \end{subfigure}
  \caption{Shape coefficient $\rho_{\rm s}$ of the shock against the optimizer iteration (Adam, then L-BFGS), one
  line per seed, at $t=0.5$ and $t=0.7$. In each panel, left: $L^2$ loss, right: Huber loss. Dashed
  line: $\rho_{\rm s}=\sqrt3/2$, below which $E_2$ has no barrier (Proposition~\ref{prop:general}). Green: the
  $L^2$ networks whose width ends below $3\ell^*$.}
  \label{fig:rho}
\end{figure}

\paragraph{Shape of the shock.} Figure~\ref{fig:rho} shows the shape coefficient $\rho_{\rm s}$ of every network
during training, at $t=0.5$ and $t=0.7$; the dot at the end of each line is the trained network. During the Adam phase,
$\rho_{\rm s}$ falls below $\sqrt3/2$ for every network. At the end of Adam training, its median at $t=0.5$ is $0.42$
(symmetric) and $0.43$ (asymmetric) with the $L^2$ loss, and $0.69$ and $0.67$ with the Huber loss. During the L-BFGS phase,
the two losses separate. With the Huber loss, $\rho_{\rm s}$ rises above $\sqrt3/2$ within the first few hundred
iterations in most networks. With the $L^2$ loss, $\rho_{\rm s}$ stays low in most networks, at about $0.3$ at
$t=0.5$, and the few networks that reach a high $\rho_{\rm s}$ do so late (seeds $6,5$ of the symmetric and asymmetric cases respectively), after more than $1000$ iterations of L-BFGS.
A shock with a high $\rho_{\rm s}$ has a barrier, but it still has to cross it to become sharp; this is what the
width shows.

\begin{figure}[h!]
  \centering
  \begin{subfigure}{0.49\textwidth}
    \centering
    \includegraphics[width=\textwidth]{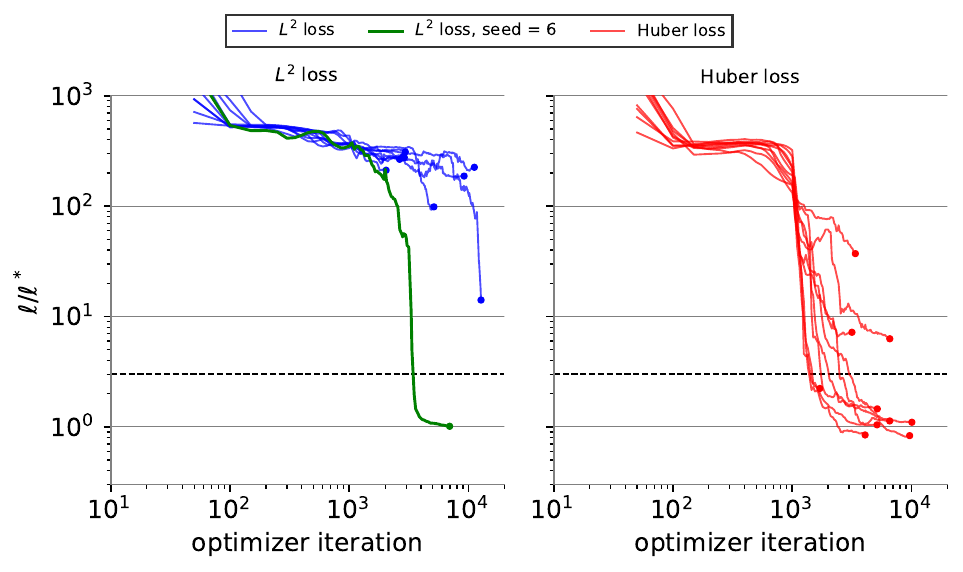}
    \caption{Symmetric case, $t=0.5$}
    \label{fig:width_sym_t05}
  \end{subfigure}\hfill
  \begin{subfigure}{0.49\textwidth}
    \centering
    \includegraphics[width=\textwidth]{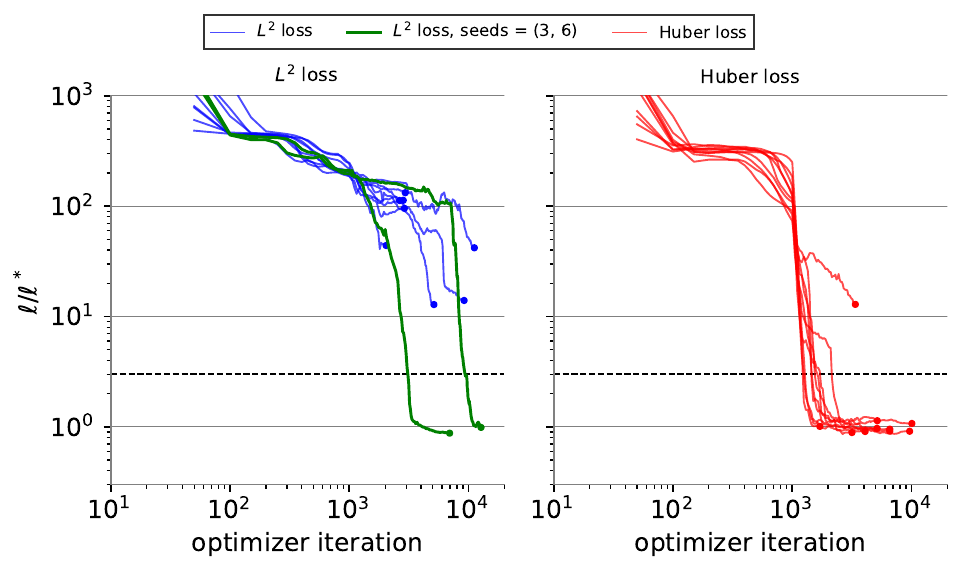}
    \caption{Symmetric case, $t=0.7$}
    \label{fig:width_sym_t07}
  \end{subfigure}

  \medskip
  \begin{subfigure}{0.49\textwidth}
    \centering
    \includegraphics[width=\textwidth]{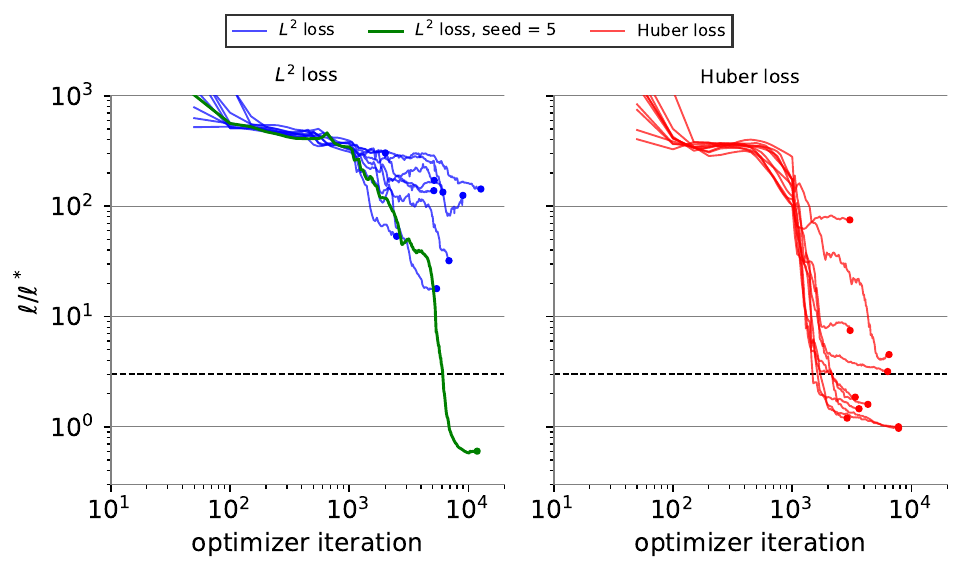}
    \caption{Asymmetric case, $t=0.5$}
    \label{fig:width_asym_t05}
  \end{subfigure}\hfill
  \begin{subfigure}{0.49\textwidth}
    \centering
    \includegraphics[width=\textwidth]{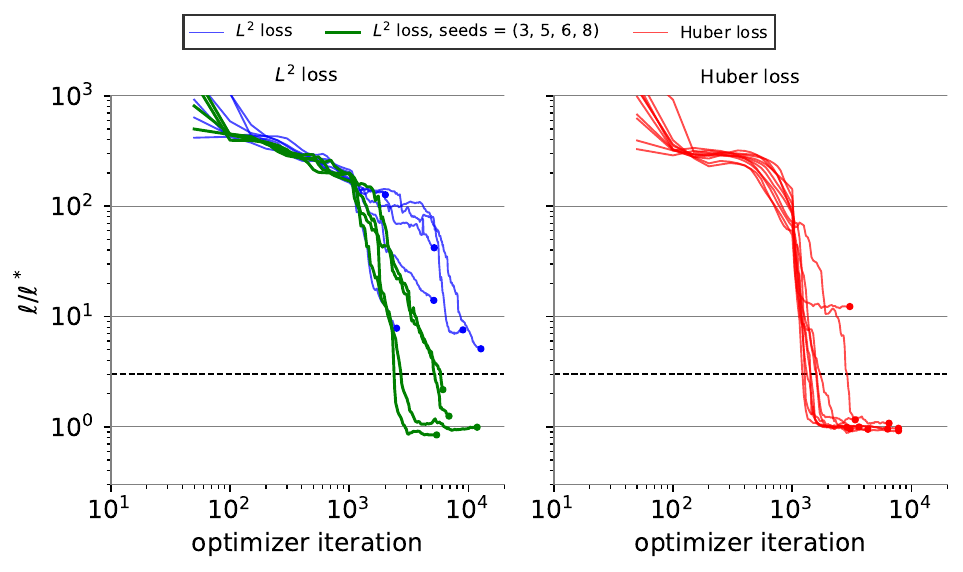}
    \caption{Asymmetric case, $t=0.7$}
    \label{fig:width_asym_t07}
  \end{subfigure}
  \caption{Width of the shock relative to the exact width $\ell^*$, against the optimizer iteration (Adam, then
  L-BFGS) at $t=0.5$ and $t=0.7$, one line per seed. In each panel, left: $L^2$ loss, right: Huber loss. Dashed line: $\ell=3\ell^*$, the
  barrier for the exact shape (Proposition~\ref{prop:stretched}). Green: the $L^2$ networks whose width ends below $3\ell^*$.}
  \label{fig:width}
\end{figure}

\paragraph{Width of the shock.} Figure~\ref{fig:width} shows the width \eqref{eq:width_measure} of the same
networks. At the end of the Adam phase no network is sharp at $t=0.5$. The width is between $315\ell^*$ and $437\ell^*$ with the $L^2$ loss, and between $107\ell^*$ and $336\ell^*$ with the Huber loss. During the L-BFGS phase, the two losses separate, as for the shape. With the Huber loss, most networks become sharp, after $400$ to $2000$ iterations at $t=0.5$. With the $L^2$ loss, at $t=0.5$, the networks that do not become sharp all keep a width above $10\ell^*$, up to about $310\ell^*$, and no network ends between $3\ell^*$ and $10\ell^*$, so most of the networks remain wide. When an $L^2$ network becomes sharp, it does so quickly, the width goes from $30\ell^*$ to below $3\ell^*$ within $300$ and $1450$ iterations at $t=0.5$ for the symmetric and asymmetric cases respectively (the same seeds $6$ and $5$ that got high $\rho_{\rm s}$).
The dashed line $3\ell^*$ is the barrier for the exact shape, for other shapes the barrier is at $\ell_+$
\eqref{eq:stationary_widths}. Computed from the profile of each trained network at $t=0.5$ and $t=0.7$, $\ell_+$ is between $2.6\ell^*$ and $4.5\ell^*$ (median $3.1\ell^*$) for the $42$ shocks with a high $\rho_{\rm s}$, and
classifying a shock as sharp with $\ell<\ell_+$ instead of $\ell<3\ell^*$ gives the same result in all $80$ cases ($40$ case for each $t \in \{0.5,0.7\}$).

\paragraph{Shape before width.}  Table~\ref{tab:gate} combines the two measurements (shape and width). Each network is counted
once at $t=0.5$ and once at $t=0.7$. The column ``sharp
only'' is empty, which means that no shock becomes sharp without a high $\rho_{\rm s}$. At $t=0.5$ or $t=0.7$, in $24$ different networks, a shock becomes sharp in $39$ cases. In $38$
of them, $\rho_{\rm s}$ exceeds $\sqrt3/2$ first, between $50$ and $1850$ iterations earlier (median $450$) while in
the remaining one, an asymmetric $L^2$ network at $t=0.7$, the shock becomes sharp $150$ iterations before.  In the column ``high $\rho_{\rm s}$ only'', $\rho_{\rm s}$ exceeds $\sqrt3/2$ at
some iteration but the shock never becomes sharp, which means that a  high
$\rho_{\rm s}$ is not sufficient. In two $L^2$ networks at $t=0.7$, $\rho_{\rm s}$ stays high to
the end of training, at $0.98$ and $0.89$, with a width of $14\ell^*$ (symmetric) and $5.1\ell^*$ (asymmetric);
these are shocks close to the smeared shocks of Section~\ref{sec:smeared}, on the wide side of the barrier. The
difference between the two losses is in the last column, in most $L^2$ networks $\rho_{\rm s}$ never becomes
high, and in almost every Huber network it does. Most of these $L^2$ networks (24 cases) end wider than $30\ell^*\approx0.03$
see Table~\ref{tab:gate}   (brackets), comparable to the length $L$ over which the flow next to the shock changes, so the analysis of
Section~\ref{sec:residual}, which assumes $\ell\ll L$, does not apply to them; their low $\rho_{\rm s}$ indicates a
poorly formed shock. Of the $80$ cases in Table~\ref{tab:gate}, $54$ are narrower than $30\ell^*$ at the end of
training and none of them becomes sharp without $\rho_{\rm s}$ exceeding $\sqrt3/2$.

\begin{table}[h!]
\centering\small
\caption{Shape and width of the shock of the $10$ networks of each configuration during L-BFGS; each network is
counted once at each time. High $\rho_{\rm s}$: $\rho_{\rm s}>\sqrt3/2$ at some iteration. Sharp: $\ell<3\ell^*$ at
some iteration. In brackets: networks wider than $30\ell^*$ at the end of training.}
\label{tab:gate}
\begin{tabular}{lllcccc}
\hline
$t$ & loss & case & high $\rho_{\rm s}$ & high $\rho_{\rm s}$ & sharp & neither \\
 & & & and sharp & only & only & \\
\hline
$0.5$ & $L^2$ & symmetric & 1 & 0 & 0 & 9 (8) \\
 &  & asymmetric & 1 & 0 & 0 & 9 (8) \\
 & Huber & symmetric & 7 & 3 (1) & 0 & 0 \\
 &  & asymmetric & 6 & 3 (1) & 0 & 1 \\
\hline
$0.7$ & $L^2$ & symmetric & 2 & 1 & 0 & 7 (6) \\
 &  & asymmetric & 4 & 1 & 0 & 5 (2) \\
 & Huber & symmetric & 9 & 1 & 0 & 0 \\
 &  & asymmetric & 9 & 1 & 0 & 0 \\
\hline
\end{tabular}
\end{table}

\begin{figure}[h!]
  \centering
  \begin{subfigure}{0.95\textwidth}
    \centering
    \includegraphics[width=\textwidth]{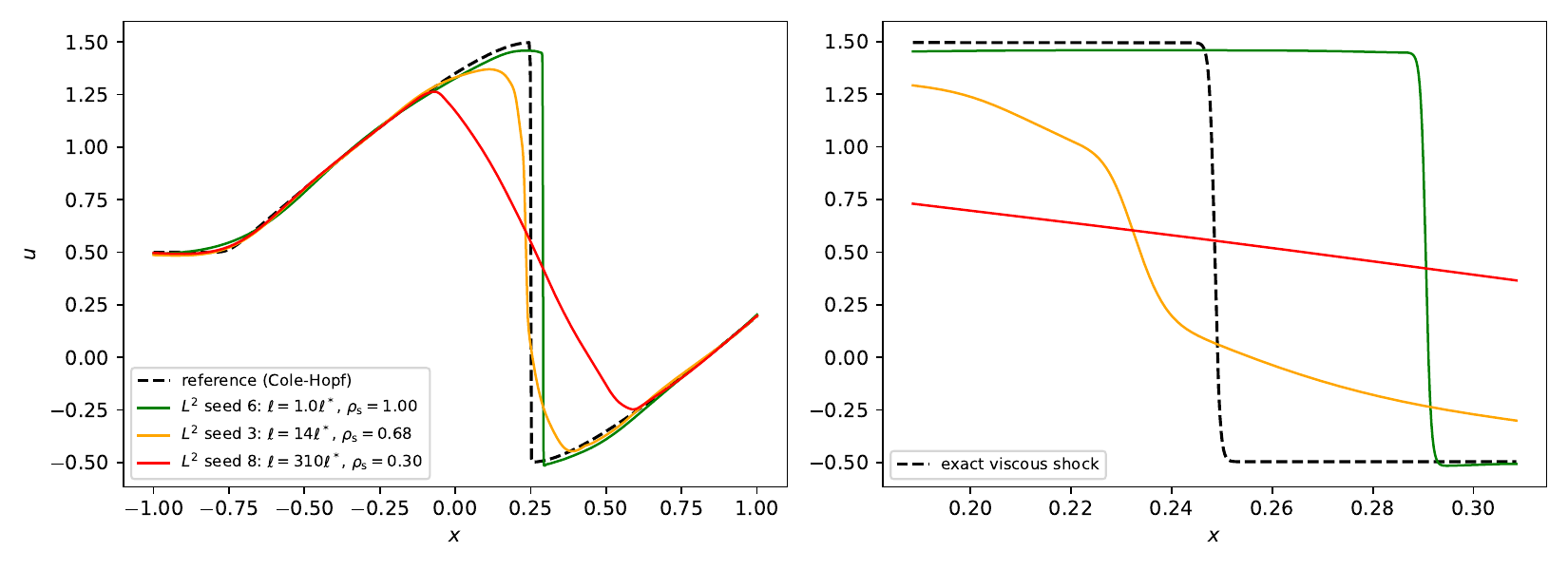}
    \caption{$t=0.5$}
    \label{fig:profiles_sym_t05}
  \end{subfigure}\hfill
  \begin{subfigure}{0.95\textwidth}
    \centering
    \includegraphics[width=\textwidth]{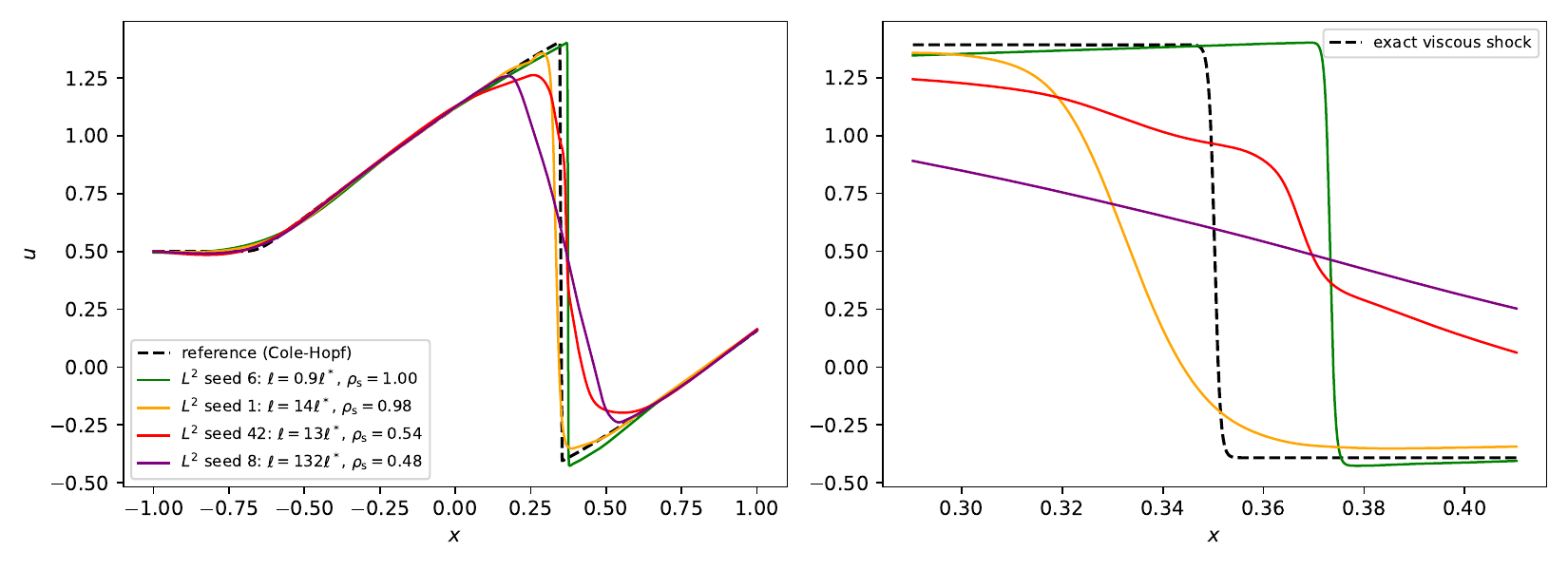}
    \caption{$t=0.7$}
    \label{fig:profiles_sym_t07}
  \end{subfigure}
  \caption{Predicted solutions of the symmetric case for different seeds at $t=0.5$ and $t=0.7$ against the reference solution (left)   and, near the shock, against the exact viscous shock (right)}
  \label{fig:profiles_sym}
\end{figure}

\paragraph{} Figure \ref{fig:profiles_sym} depicts the solution profiles of the symmetric case for different seeds with $L^2$ loss. At $t=0.5$, the only seed that exceeds $\rho_{\rm s} > \sqrt{3}/2$ is seed $6$ for the symmetric case (green line in figure \ref{fig:rho_sym_t05}), the same seed that is also sharp in figure \ref{fig:width_sym_t05} (crossing the barrier $3\ell^*$), this seed is confirmed to have the right shape and width of the reference solution see left panel of figure \ref{fig:profiles_sym_t05}, although misplaced see the right panel of figure \ref{fig:profiles_sym_t05}, whereas the other seeds got a wrong shape and width (with seed $8$ having a very wide width). At $t=0.7$, seeds $1$ and $42$ have almost
the same width, but seed $1$ (the only blue line that crosses the dashed line $\rho_{\rm s} = \sqrt{3}/2$ in the shape figure \ref{fig:rho_sym_t07}) has the exact shape ($\rho_{\rm s}=0.98$) and seed $42$ does not ($\rho_{\rm s}=0.54$). Similarly to $t=0.5$, 
seed $6$ at $t=0.7$ is sharp and has the exact shape, but its shock lies ahead of the reference; Section~\ref{sec:residual}
does not constrain the position of the shock. Seed $8$ is very wide (this seed is among the ones that end wider than $30 \ell^*$ and are reported in table \ref{tab:gate} in brackets). 

\paragraph{Comparison with Section~\ref{sec:residual}.} The trained networks agree with the two conditions of Section~\ref{sec:residual}. The two losses
differ in the  condition ($\rho_{\rm s} \ge \sqrt{3}/2$). With the $L^2$ loss, the shape of most networks stays far from the exact one, and $E_2$ then decreases as the shock widens. With the Huber loss, the shape becomes close to the exact one early in L-BFGS, and most shocks become sharp. Notice that Section~\ref{sec:residual} describes only the loss, not the training path so it does not explain why the shape of the $L^2$ networks stays far from the exact one. 

\begin{figure}[h!]
  \centering
  \includegraphics[width=\textwidth]{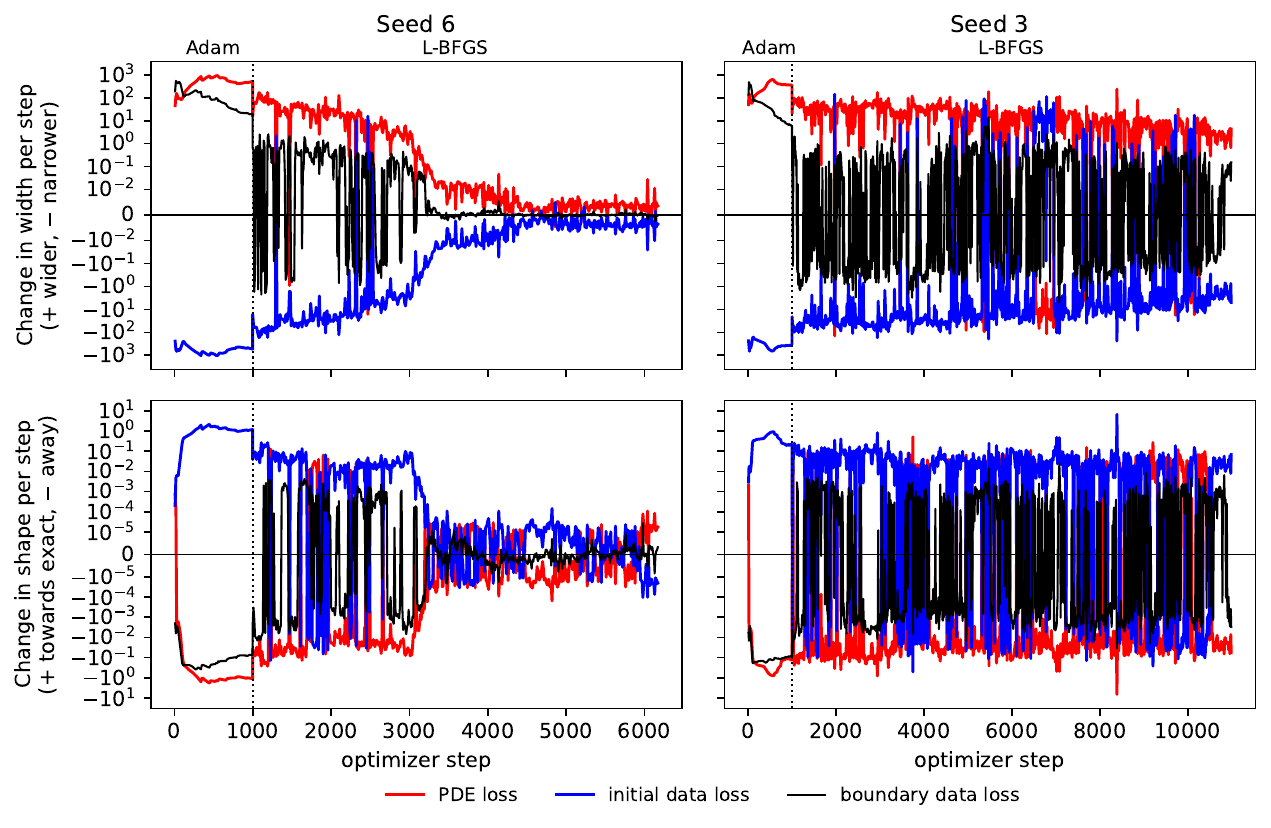}
  \caption{Change of the width $\ell/\ell^*$ (top) and of the shape coefficient $\rho_{\rm s}$ (bottom) of the
  shock at $t=0.5$ caused by each loss term in each optimizer step, for two symmetric $L^2$ networks: $1000$ steps
  of Adam followed by L-BFGS (dotted line). PDE loss (red), initial data loss (blue), boundary data loss (black), the
  three add up to the change in the step. The curves are the changes caused by each term, not the values of the loss terms more details are in appendix \ref{app:push}.}
  \label{fig:push}
\end{figure}

To see why, and how an $L^2$ shock can still become sharp (seed $6$ in the symmetric case), we split the loss into the PDE loss, the initial data loss and the boundary data loss, and compute, in every step of Adam and L-BFGS, how much each term changes the width and the shape of the shock at $t=0.5$, the three changes add up to
the change in the step, appendix~\ref{app:push} describes how these values are computed. Figure~\ref{fig:push} shows this for seed $6$, the only symmetric $L^2$ network that becomes sharp at $t=0.5$, and seed $3$, which ends at about $15\ell^*$ with $\rho_{\rm s}<\sqrt3/2$ and is not sharp at $t=0.5$. In both networks and with both optimizers, the PDE loss
widens the shock in $89$--$100\%$ of the steps and in most steps, it moves its shape away from the exact one.  The remaining steps are the short spikes in Figure \ref{fig:push}, where all terms change sign at once, they come from the L-BFGS curvature estimate, which mixes the terms. 

In seed $6$,
while the shock narrows from $30\ell^*$ to $3\ell^*$, and in seed $3$, once it is narrower than $30\ell^*$, the
PDE loss widens it in every recorded iteration, as Section~\ref{sec:residual} predicts,  first with
$\rho_{\rm s}<\sqrt3/2$, where $E_2$ decreases at every width, and then, in seed $6$, after $\rho_{\rm s}$ exceeds
$\sqrt3/2$, on the wide side of the barrier ($\ell > 3\ell^*$). The shock becomes sharper only because the initial data loss pulls it
the other way, towards a narrower shock with the exact shape. The two contributions nearly cancel, and the initial
data loss wins by a few percent at most, so the shock narrows slowly. In seed $6$ the initial data loss wins long
enough for the shape to cross $\sqrt3/2$ during L-BFGS with the shock becomes sharp $100$ L-BFGS iterations later and all contributions then fall by more than three orders of magnitude, below $3\ell^*$ the PDE loss still widens it slightly, through the rest of the solution rather than the shock itself (Appendix~\ref{app:push}). In seed $3$, $\rho_{\rm s}$ stays below
$0.65$ during L-BFGS, the two stay nearly balanced, and the shock narrows only slowly, to about $15\ell^*$ when
training stops. In these networks, a sharp shock is therefore imposed by the initial data loss, against the PDE
loss.

During LBFGS phase, The boundary data loss (black line in Figure \ref{fig:push}), imposed far from the shock,
plays a minor role, 
its contribution is small compared with the other two terms. 
\paragraph{Errors.} Table~\ref{tab:errors} gives the errors. The two losses have similar errors: the shock is
misplaced by about $0.05$ in both cases, and the RMSE is about $0.2$. The Huber loss makes the shock sharper, but
not better placed.

\begin{table}[h!]
\centering\small
\caption{Position error $|x_\theta-x_s|$ of the shock and RMSE against the reference solution over
$[-1,1]\times[0,1]$, mean $\pm$ standard deviation over the $10$ networks of each configuration.}
\label{tab:errors}
\begin{tabular}{llccc}
\hline
case & loss & position error, $t=0.5$ & position error, $t=0.7$ & RMSE \\
\hline
symmetric  & $L^2$ & $0.065\pm0.062$ & $0.023\pm0.018$ & $0.22\pm0.04$ \\
           & Huber & $0.046\pm0.036$ & $0.049\pm0.036$ & $0.20\pm0.08$ \\
asymmetric & $L^2$ & $0.061\pm0.038$ & $0.042\pm0.012$ & $0.24\pm0.03$ \\
           & Huber & $0.041\pm0.042$ & $0.046\pm0.034$ & $0.20\pm0.08$ \\
\hline
\end{tabular}
\end{table}
\newpage
\subsection{2D Euler equations: Configuration $4$} \label{sec:exp_euler}
We now test the results of Section~\ref{sec:residual} on a two-dimensional Riemann problem for the viscous Euler equations, system \eqref{eq:claw} with $U=(\rho,\rho u,\rho v,\mathcal{E})$, $F_1=(\rho u,\ \rho u^2+p,\ \rho uv,\ u(\mathcal{E}+p))$, $F_2=(\rho v,\ \rho uv,\ \rho v^2+p,\ v(\mathcal{E}+p))$, $\mathcal{E}=\frac{p}{\gamma-1}+\frac12\rho(u^2+v^2)$,
$\gamma=1.4$ and $\nu=2.5\times10^{-4}$.  As in Section~\ref{sec:residual}, the same viscosity $\nu$ acts on all
four conserved variables, this is an artificial viscosity that makes the shocks thin smooth layers, not the
physical Navier--Stokes viscosity. The space--time domain is $\{(x,y,t)\in[0,1]\times[0,1]\times[0,t_{\rm end}]\}$,
with $t_{\rm end}=0.25$. The domain is divided into four quadrants around $(0.5,0.5)$, each initialized with a
constant state, such that neighboring states are connected by a shock wave. We consider configuration~4 of
Lax and Liu \cite{lax1998riemann}, the initial states are listed in Table~\ref{tab:riemann_ic}. They evolve into
four interacting shock waves. The boundary values are the exact one-dimensional Riemann solutions along the edges.

\begin{table}[ht]
\centering\small
\caption{Initial states of the two-dimensional Riemann problem (configuration~4 of \cite{lax1998riemann}).}
\label{tab:riemann_ic}
\begin{tabular}{llcccc}
\hline
region & quadrant & $\rho$ & $u$ & $v$ & $p$ \\
\hline
1 & $x>0.5,\ y>0.5$ & $1.1$    & $0$      & $0$      & $1.1$  \\
2 & $x<0.5,\ y>0.5$ & $0.5065$ & $0.8939$ & $0$      & $0.35$ \\
3 & $x<0.5,\ y<0.5$ & $1.1$    & $0.8939$ & $0.8939$ & $1.1$  \\
4 & $x>0.5,\ y<0.5$ & $0.5065$ & $0$      & $0.8939$ & $0.35$ \\
\hline
\end{tabular}
\end{table}

\begin{figure}
    \centering
    \includegraphics[width=0.5\linewidth]{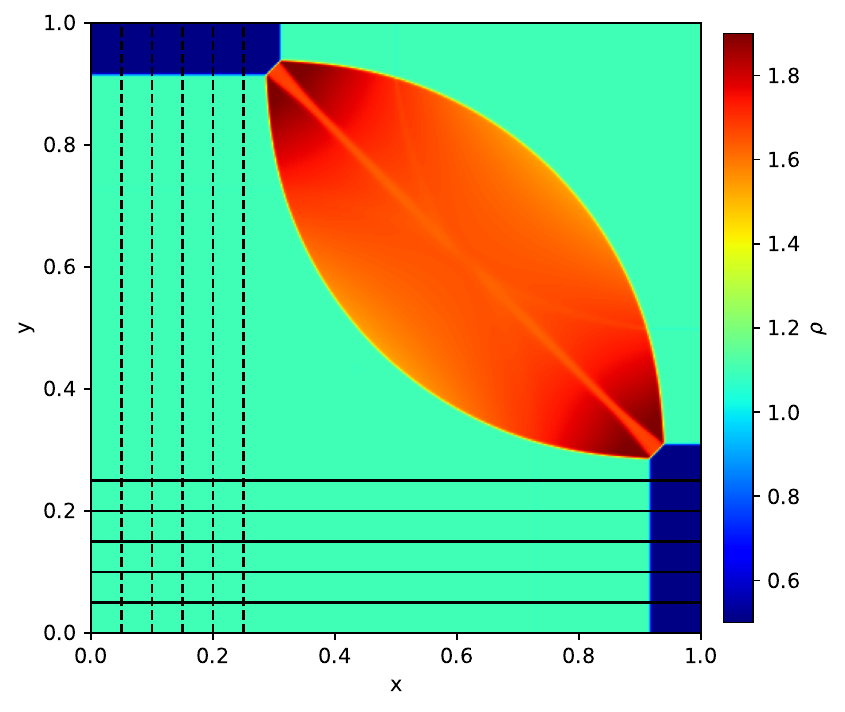}
    \caption{Cuts used to measure the two fast shocks, on the density reference computed using the hyperbolic solver PyClaw \cite{pyclaw-sisc} at $t=0.25$. Along each cut ($x=c$ for the upper shock, $y=c$ for the right shock, $c=0.05,\dots,0.25$), the shock is a straight one-dimensional shock with known states, speed and position.}
    \label{fig:cuts}
\end{figure}

The network takes $(x,y,t)$ as input and returns $(\rho_\theta,p_\theta,u_\theta,v_\theta)$, from which the conserved variables and the fluxes in the residual are computed. We study the two fast shocks of region $3$, the upper one, between regions $3$ and $2$, at $y=0.5+st$, and the right one, between regions $3$ and $4$, at $x=0.5+st$, with $s=1.657$. Away from the
center, along the cuts $x=c$ (upper shock) and $y=c$ (right shock) with $c=0.05,0.1,\dots,0.25$, each of them is a
straight one-dimensional shock with known states, speed and position, and its exact viscous profile gives
$\ell^*=9.92\times10^{-4}$, close to that of Burgers' equation see Figure \ref{fig:cuts} . On each cut, the width is computed from equation
\eqref{eq:width_measure} with the density, $\ell=\Delta\rho/(2\max|\partial_n\rho_\theta|)$, where $n$ is the
coordinate along the cut, and $\rho_{\rm s}$ is computed from equation \eqref{eq:rho_s} with $\partial_nF_n(U_\theta)-s\,\partial_nU_\theta$ in place of $G'$ and $\partial_n^2U_\theta$ in place of $\Phi''$, over $|n-n_\theta|\le\min(10\ell,0.25)$.
To our knowledge, the width and shape of the shocks of this problem have not been measured against their exact viscous profile.
Unlike in Burgers' equation, the shocks are present in the initial data, and the networks obtain the shape of the
shock early in training consequently the width is then the only obstacle, and this problem tests the barrier $3 \ell^*$ of Proposition~\ref{prop:stretched} alone. Therefore, a cut with a width less than $3\ell^*$ is considered to be sharp. 

\begin{figure}[h!]
    \centering
    \includegraphics[width=0.95\linewidth]{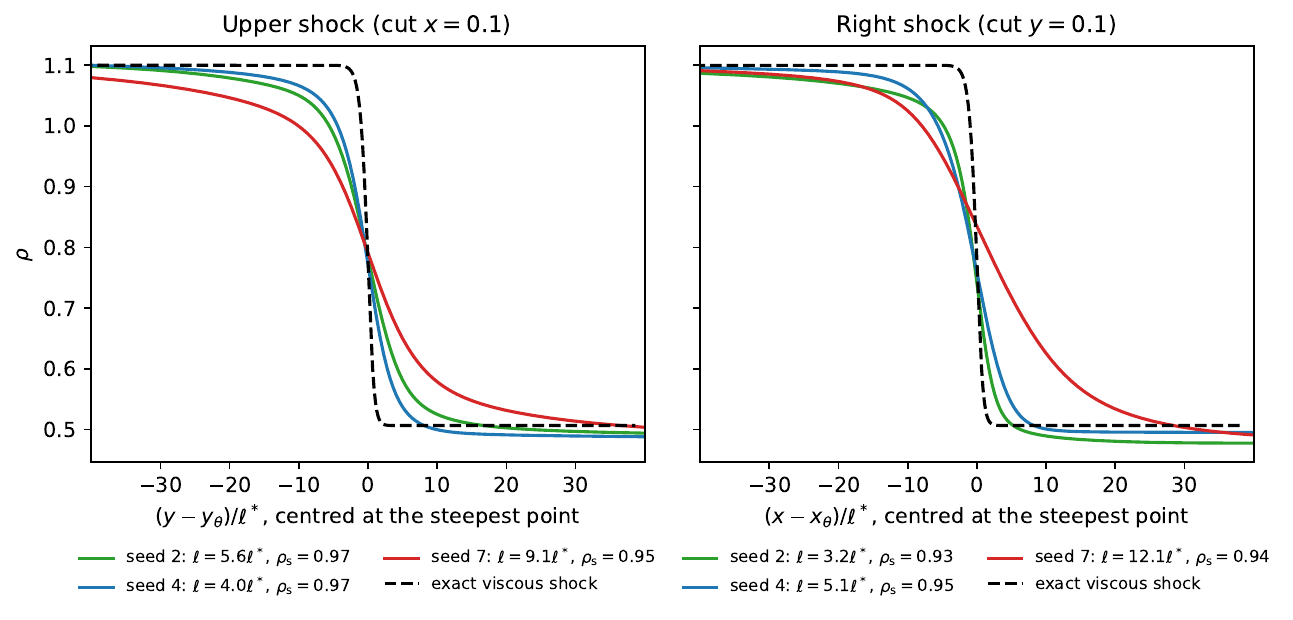}
    \caption{Density at $t=0.25$ across the upper shock (cut $x=0.1$, left) and the right shock (cut $y=0.1$, right), for three networks trained with the $L^2$ loss (seeds $2$, $4$ and $7$), all with $\rho_{\rm s}>\sqrt3/2$. Each profile is centered at its steepest point ($y_\theta$ or $x_\theta$). Dashed line: exact viscous shock. The trained shocks are $3$ to $12$ times wider than the exact one}
    \label{fig:euler_seeds}
\end{figure}

In the training of the upper shock (cuts $x=0.1$ and $0.2$, at $t=0.1$, $0.2$ and $0.25$), $\rho_{\rm s}$ exceeds $\sqrt3/2$ in every network, with both
losses, within the first $5000$ iterations. With the $L^2$ loss, none of these $60$ shocks becomes sharp, while with
the Huber loss, $5$ of them do, between $18600$ and $28100$ iterations, long after $\rho_{\rm s}$ has become high.
Table~\ref{tab:euler} gives the trained shocks at $t=0.25$. With the $L^2$ loss, most shocks keep a high $\rho_{\rm s}$ ($83$ of the $100$ cuts) and stays on the wide side of the barrier, at a median
width of $4.7\ell^*$ (upper) and $5.5\ell^*$ (right), whereas only $4$ of the $100$ cuts are sharp, all on the right shock of one network, with $\rho_{\rm s}$ slightly below $\sqrt3/2$ ($0.82$--$0.84$). Figure~\ref{fig:euler_seeds} shows three of these $L^2$ networks where their shocks have a shape close to the exact one, but are wider.
With the Huber loss, the shocks are slightly narrower, with a median width of $3.8\ell^*$ and $4.1\ell^*$, and
$20$ cuts are sharp. Every sharp cut has a high $\rho_{\rm s}$, except on the right shock of one network (the
same seed with both losses), its profile has a sharp core and a long tail on the dense side, which lowers
$\rho_{\rm s}$. No cut is narrower than $2.4\ell^*$. With the $L^2$ loss, the shocks therefore have a high
$\rho_{\rm s}$, and so a barrier as Proposition~\ref{prop:general} predicts, but do not cross it. At earlier
times the shocks are much wider with both losses, with a median of $16$ to $24\ell^*$ at $t=0.2$ and $60$ to
$70\ell^*$ at $t=0.1$, which Section~\ref{sec:residual} does not explain. At $t=0.25$, for the cuts with a high $\rho_{\rm s}$, the barrier $\ell_+$ of each profile is between $1.9\ell^*$ and $4.6\ell^*$ (median $3.3\ell^*$), and no $L^2$ cut is narrower than its own $\ell_+$.

These findings align well with a previous study of this problem see \cite{KUMAR2026106975}, which reported that PINNs place the four shocks correctly (correct locations) but diffuse them (wide widths).
\begin{table}[h!]
\centering\small
\caption{Fast shocks of the Euler equations (configuration 4) at $t=0.25$: $10$ networks per loss, $5$ cuts per
shock, $50$ cuts in each row. Width $\ell/\ell^*$: median and range over the cuts. Sharp: $\ell<3\ell^*$.}
\label{tab:euler}
\begin{tabular}{llcccc}
\hline
loss & shock & $\ell/\ell^*$ & sharp & median $\rho_{\rm s}$ & $\rho_{\rm s}>\sqrt3/2$ \\
\hline
$L^2$ & upper & $4.7$ \ [$3.3$--$9.4$]  & $0$  & $0.95$ & $38$ \\
      & right & $5.5$ \ [$2.4$--$12.4$] & $4$  & $0.95$ & $45$ \\
Huber & upper & $3.8$ \ [$2.4$--$11.7$] & $12$ & $0.94$ & $42$ \\
      & right & $4.1$ \ [$2.4$--$9.9$]  & $8$  & $0.95$ & $40$ \\
\hline
\end{tabular}
\end{table}

\begin{figure}[h!]
  \centering
  \includegraphics[width=\textwidth]{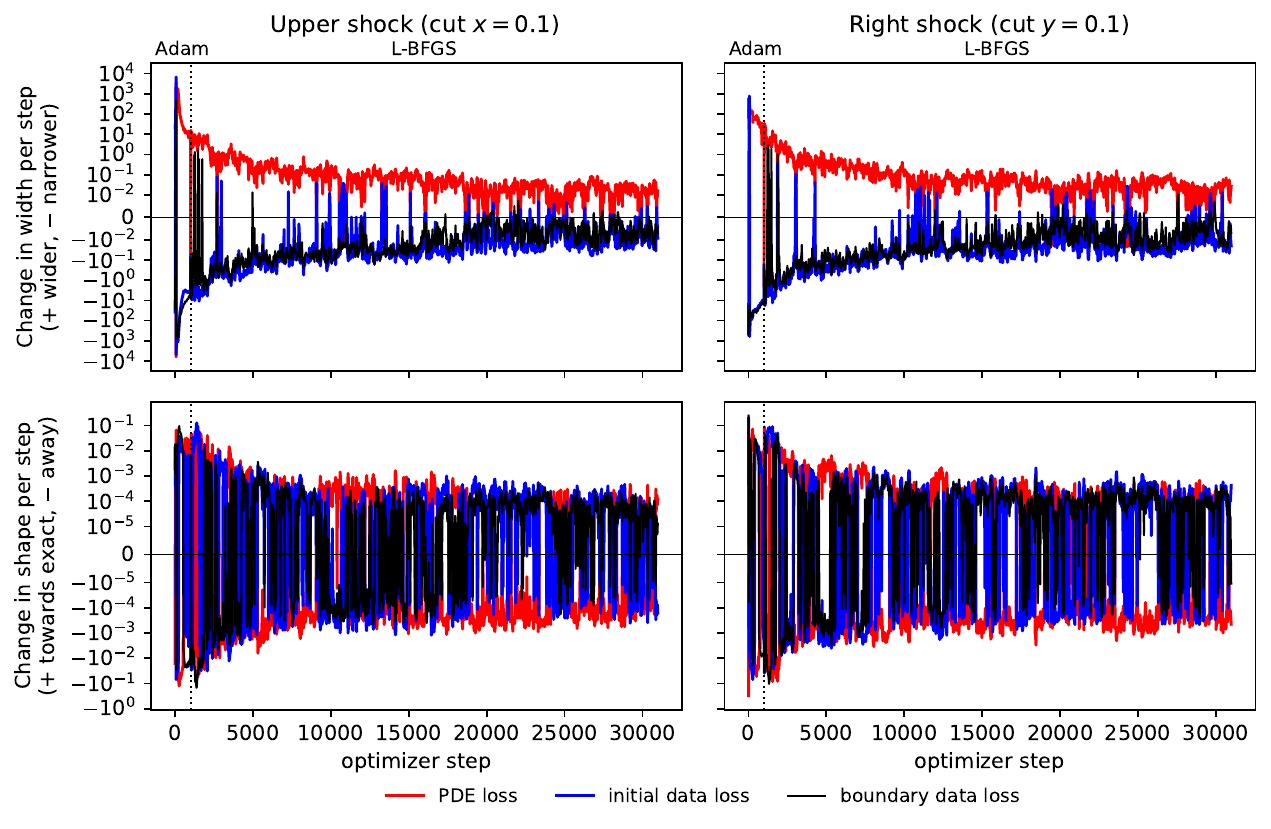}
  \caption{Change of the width $\ell/\ell^*$ (top) and of the shape coefficient $\rho_{\rm s}$ (bottom) of the upper
  shock (cut $x=0.1$, left) and of the right shock (cut $y=0.1$, right) at $t=0.25$ caused by each loss term in each
  optimizer step, for the $L^2$ network of seed $7$: $1000$ steps of Adam followed by L-BFGS (dotted line). PDE loss
  (red), initial data loss (blue), boundary data loss (black), the three add up to the change in the step. The curves
  are the changes caused by each term, not the values of the loss terms.}
  \label{fig:push_euler}
\end{figure}

As for Burgers' equation, we compute how much the PDE loss, the
initial data loss and the boundary data loss change the width and the shape of the two shocks in every step
(Appendix~\ref{app:push}), on the cuts $x=0.1$ (upper shock) and $y=0.1$ (right shock) at $t=0.25$, for the $L^2$
network of seed $7$, one of the widest at the end of training ($9.1\ell^*$ and $12.1\ell^*$). Figure~\ref{fig:push_euler}
presents the result. On both shocks, $\rho_{\rm s}$ exceeds $\sqrt3/2$ in the first $1200$ iterations of L-BFGS and stays
above it, so during almost all of L-BFGS the shocks are on the wide side of the barrier($\ell > 3\ell^*$), where
Section~\ref{sec:residual} predicts that the PDE loss widens them. It does so in $97$--$98\%$ of the L-BFGS
iterations, and in all of them while the shocks narrow from $100\ell^*$ to $30\ell^*$. The initial data loss pulls the
other way, and so does the boundary data loss, unlike in Burgers' equation, the shocks in this test case reach the edges of the
domain, and the boundary data contain the jump. The boundary data loss narrows the shocks in $97\%$ of the
iterations, by about a third of the change caused by the PDE loss (median). The three contributions nearly cancel,
the net change is about $3\%$ of that of the PDE loss (median), and the shocks narrow slowly, below $30\ell^*$ only
after about $8000$ iterations. Once $\rho_{\rm s}$ exceeds $\sqrt3/2$, the shape is close to the exact one and the
loss terms barely change it, the change caused by the PDE loss is about $50$ to $100$ times smaller than before, it
changes sign often, and $\rho_{\rm s}$ stays between $0.86$ and $0.97$ until the end of training. As in Burgers' equation, the shocks become sharper because of the data losses, against the PDE loss.

\section{Discussion}
\label{sec:discussion}
We have shown that the squared residual energy $E_2$ of a smeared viscous shock with the exact shape is zero at the exact width
$\ell^*$, has a maximum at $3\ell^*$, and decreases for wider shocks, and beyond $3\ell^*$, the $L^2$ loss rewards a
shock for becoming wider. For any shape, this barrier exists only if the shape coefficient $\rho_{\rm s}$ exceeds
$\sqrt3/2$, and its position is given by $\ell_+$. With the $p$th power of the residual, the barrier moves to larger
widths as $p$ decreases to $1$, and the $L^1$ residual energy has no barrier (the Huber loss keeps a barrier, but
for the Burgers shock with the threshold used in our experiments it lies at about $53\ell^*$). These results concern
the loss of a shock of given width and shape and they do not depend on the neural network.

The $60$ trained networks agree with these results. For Burgers' equation cases, a shock became sharp only after its shape coefficient exceeded $\sqrt3/2$, although a high $\rho_{\rm s}$ alone was not enough, and $3\ell^*$ separated the sharp shocks from the wide ones as well as the barrier $\ell_+$ of each network. With the $L^2$ loss, most networks kept a shape far from the exact one, for which the loss decreases as the shock widens, and remained wide. With the Huber loss, most networks reached the exact shape and became sharp, but their shocks were not better placed. For the Euler equations, with the $L^2$ loss, most shocks reached a high $\rho_{\rm s}$ early in training and stayed on the wide side of the barrier within the iterations we used, and the Huber loss gave only a small gain. The Huber networks became sharp from widths beyond the Huber barrier, so the Huber barrier alone does not explain their gain.

Splitting each optimizer step into the contributions of the loss terms reveals how the networks become sharp. In the
networks we examined, for Burgers' equation and for the Euler equations, the PDE loss widens the shock in almost
every step, as Section~\ref{sec:residual} predicts on the wide side of the barrier, while the initial data loss, and
for the Euler equations also the boundary data loss, make it narrower. The two nearly cancel, so the shocks narrow
slowly, and a sharp shock is imposed by the data losses against the PDE loss. Below $3\ell^*$, the PDE loss still
widens the shock slightly, through the rest of the solution rather than the shock itself. The barrier is therefore
one part of the training dynamics, not a complete explanation of why trained PINNs smear shocks.
\paragraph{Limitations.} This analysis assumes a thin, planar shock traveling between constant states, with a
width that does not change in time and the same viscosity in every equation. The widest trained shocks, of hundreds
of $\ell^*$, are not thin, and the analysis does not apply to them. For the Euler equations, the width still changes
in time at $t=0.25$; this changes $E_2$ but not its form (Appendix~\ref{app:time}). The PINN loss is a sum over
$10^4$ collocation points, and a layer of width $3\ell^*$ contains only about $30$ of them, so the sampled loss can
differ from the integral $\mathcal{L}_2$ near a sharp shock. Finally, the
residual energy does not depend on the position of the shock, so a sharp shock can still be misplaced, as seed $6$
shows for the symmetric Burgers case.
\paragraph{Future work.} Two questions are still to be answered. The first is why $L^2$ training keeps a shape far from the exact
one: the analysis only describes the loss, not the path of the optimizer, and the split of the loss terms shows that the
PDE loss moves the shape away from the exact one while the data losses bring it back. The second is how to fix the
position of a shock, which the residual does not see and which only the initial and boundary data can determine. Other types of discontinuities such as contact discontinuities and slip lines are still to be analyzed.

\section*{Acknowledgements}
Esteban Ferrer acknowledges the funding from the European Union (ERC, Off-coustics, project number 101086075). Views and opinions expressed are, however, those of the authors only and do not necessarily reflect those of the European Union or the European Research Council. Neither the European Union nor the granting authority can be held responsible for them.
Esteban Ferrer acknowledges the funding received by the Grant DeepCFD (Project No. PID2022-137899OB-I00) funded by MICIU/AEI/10.13039/501100011033 and by ERDF, EU.
The computations were performed on the free GPU resources (NVIDIA Tesla T4) provided by Kaggle.

\section*{Author contributions}
Kheir-eddine Otmani: Conceptualization, Data curation, Formal analysis, Investigation, Methodology, Resources, Software, Supervision, Validation, Visualization, Writing - Original Draft, Writing - Review \& Editing; Abdelhalim Azzouz: Formal analysis, Investigation, Supervision, Validation; Nourelhouda Groun: Investigation, Validation, Writing - Review \& Editing; Esteban Ferrer: Formal analysis, Funding acquisition, Investigation, Supervision, Validation, Writing - Review \& Editing; 

\section*{Declaration of competing interest}
The authors declare that they have no known competing financial interests or personal relationships that could have appeared to influence the work reported in this paper. 

\section*{Data availability}
The data that support the findings of this study are available from the corresponding author upon reasonable request.
\newpage
\appendix
\section{Burgers' equation: exact shock and other shapes}
\label{app:shapes}

\subsection{The exact viscous shock}
For $F(u)=u^2/2$, the Rankine--Hugoniot condition gives $s=(u_L+u_R)/2$, and
$G=\frac12\Phi^2-s\Phi-c=\frac12(\Phi-u_L)(\Phi-u_R)$, which vanishes at both end states.
With $\Delta=u_L-u_R>0$ and $\Phi(z)=s-\frac{\Delta}{2}\tanh z$,
\[
  \Phi-u_L=-\tfrac{\Delta}{2}(1+\tanh z),\qquad \Phi-u_R=\tfrac{\Delta}{2}(1-\tanh z),\qquad
  G=-\tfrac{\Delta^2}{8}\operatorname{sech}^2 z,\qquad \Phi'=-\tfrac{\Delta}{2}\operatorname{sech}^2 z .
\]
Integrating \eqref{eq:profile_ode} once, with $G$ and $\Phi'$ vanishing at $\pm\infty$, gives
$\nu\,\Phi'=\ell^*\,G$, which holds if and only if $\ell^*=4\nu/\Delta$.
Since $G'=(\Phi-s)\,\Phi'=\frac{\Delta^2}{4}\tanh z\,\operatorname{sech}^2 z$,
\[
  A=\frac{\Delta^4}{16}\int_{\mathbb R}\tanh^2 z\,\operatorname{sech}^4 z\,dz=\frac{\Delta^4}{16}\int_{-1}^{1}w^2(1-w^2)\,dw
  =\frac{\Delta^4}{60},\qquad
  A_1=\frac{\Delta^2}{4}\int_{\mathbb R}|\tanh z|\operatorname{sech}^2 z\,dz=\frac{\Delta^2}{4},
\]
with $w=\tanh z$.

\subsection{Other shapes} \label{app:other_shapes}
We replace $\tanh$ in the exact profile by another function $f$ increasing from $-1$ to $1$,
$\Phi=s-\frac{\Delta}{2}\,f(z)$. All shapes then connect the same states $u_L$ and $u_R$ with the same
center $s$; only the shape of the transition changes. We compare
\[
  f(z)=\tanh z,\qquad f(z)=\operatorname{erf}z,\qquad f(z)=\tfrac{2}{\pi}\arctan z,\qquad
  f(z)=2\,S\!\left(\tfrac{z+1}{2}\right)-1,
\]
where $\operatorname{erf}z=\frac{2}{\sqrt\pi}\int_0^z e^{-t^2}\,dt$ is the error function, and
$S(t)=3t^2-2t^3$ on $[0,1]$, extended by $0$ for $t<0$ and $1$ for $t>1$ (cubic smoothstep), and
evaluate $\rho_{\rm s}$ and $E_2(\ell)$ of equation \eqref{eq:E2_general}.
Replacing $f(z)$ by $f(az)$ only changes the width $\ell$ into $\ell/a$, so $\rho_{\rm s}$ and the ratio of the
minimum to the maximum of $E_2$ do not depend on how each shape is scaled. The integrals are computed numerically.

\begin{table}[h]
\centering
\begin{tabular}{lcc}
\toprule
Shape & $\rho_{\rm s}$ & $\min E_2/\max E_2$ \\
\midrule
$\tanh$ (exact)      & $1$     & $0$ \\
$\operatorname{erf}$ & $0.990$ & $0.12$ \\
$\arctan$            & $0.934$ & $0.69$ \\
cubic smoothstep     & $0.804$ & no barrier \\
\bottomrule
\end{tabular}
\caption{Shape coefficient and depth of the barrier for four shock shapes of Burgers' equation.}
\label{tab:shapes}
\end{table}

The closer $\rho_{\rm s}$ is to $1$, the lower the minimum of $E_2$ compared with its maximum (Table~\ref{tab:shapes}). The smoothstep
shape has $\rho_{\rm s}<\sqrt3/2\approx0.866$, so $E_2$ decreases for all $\ell$: for this shape the $L^2$ loss
rewards widening at every width.
\section{The $L^p$ and Huber residual energy}
\label{app:lp_huber}
For the exact shape and $p\ge1$, let
\[
  E_p(\ell)=\int_{-\infty}^{\infty}|r|^p\,d\xi .
\]
With the residual $r=\frac{G'}{\ell}\big(1-\frac{\ell^*}{\ell}\big)$ of the proof of Proposition~\ref{prop:stretched}
and $d\xi=\ell\,dz$,
\[
  E_p(\ell)=A_p\,\ell^{1-p}\Big|1-\frac{\ell^*}{\ell}\Big|^p,\qquad A_p=\int_{-\infty}^{\infty}|G'(z)|^p\,dz .
\]
For $p=2$ and $p=1$ this is \eqref{eq:E2E1_main}. For $\ell>\ell^*$,
\[
  \frac{d}{d\ell}\ln E_p=\frac{1-p}{\ell}+\frac{p\,\ell^*}{\ell(\ell-\ell^*)},
\]
which is zero at
\[
  \ell_{\max,p}=\frac{2p-1}{p-1}\,\ell^*,
\]
positive below it and negative above it. For $p>1$, $E_p$ therefore has a single maximum on $\ell>\ell^*$, a
barrier at $3\ell^*$ for $p=2$, which moves towards $2\ell^*$ as $p\to\infty$ and to infinity as $p\to1$. For
$p=1$, $E_1$ increases for all $\ell>\ell^*$ and has no barrier.

For the Huber loss $h_c$ \eqref{eq:huber}, the residual energy of the smeared shock with the exact shape is
\[
  E_H(\ell)=\ell\int_{-\infty}^{\infty}h_c\!\left(\frac{|G'(z)|}{\ell}\Big|1-\frac{\ell^*}{\ell}\Big|\right)dz .
\]
It is zero at $\ell^*$ and positive for $\ell>\ell^*$. For large $\ell$ the residual is smaller than $c$ everywhere,
so $E_H=E_2$, which tends to zero. $E_H$ therefore has a maximum at a finite width $\ell>\ell^*$ so the Huber loss
does not remove the barrier, but moves it to larger widths. Table~\ref{tab:huber_barriers} gives its position for
the Burgers shock of Figure~\ref{fig:profiles}, computed by numerical integration.
\begin{table}[h]
\centering
\caption{Position of the maximum of the Huber residual energy of the Burgers shock ($u_L=1$, $u_R=-1$,
$\nu=5\times10^{-4}$) for different thresholds $c$.}
\label{tab:huber_barriers}
\begin{tabular}{rr}
\toprule
$c$ & $\ell_{\max}/\ell^*$ \\
\midrule
$0.01$ & $155$ \\
$0.1$  & $53$ \\
$1$    & $18.5$ \\
$10$   & $6.7$ \\
$100$  & $3.0$ \\
\bottomrule
\end{tabular}
\end{table}
For large $c$, the Huber loss is the $L^2$ loss and the barrier returns to $3\ell^*$.
\section{Gradient-based optimizers and Proposition~\ref{prop:stretched}}
\label{app:frozen}
Proposition \ref{prop:stretched} gives $E_2$ for smeared exact-shaped shocks, here we test whether optimizers actually widen the shocks wider than $3\ell^*$ and sharpen the ones less than $3\ell^*$. For this,
we train the smeared exact shaped shock of the steady Burgers equation, $u\,u'=\nu u''$ on $[-1,1]$ with $u(\mp1)=\pm1$
and $\nu=5\times10^{-4}$, keeping its shape, states and position fixed: $u(x)=-\tanh(x/\ell)$, where only the width
$\ell$ is trained (no neural network is involved with the only unknown is $\ell$), from $\ell_0=2\ell^*$, $3.5\ell^*$ or $10\ell^*$. The loss is the $L^2$ residual loss on $10^4$ random points
plus the boundary term. Table~\ref{tab:optimizers} gives the final width for several optimizers where all of them sharpen
the shock from $2\ell^*$ and widen it from $3.5\ell^*$ and $10\ell^*$, as predicted by Proposition~\ref{prop:stretched}.

\begin{table}[h!]
\centering\small
\caption{Final width $\ell/\ell^*$ of the smeared exact shock with only its width trained, $L^2$ loss, after $5000$ steps (L-BFGS: at convergence); range over $3$ seeds. $\approx10^3$: the shock fills the domain.}
\label{tab:optimizers}
\begin{tabular}{lcccc}
\hline
optimizer & step & from $2\ell^*$ & from $3.5\ell^*$ & from $10\ell^*$ \\
\hline
Gradient descent               & $10^{-3}$ & $1.0$  & $635$--$663$   & $660$--$680$ \\
Gradient descent + momentum    & $10^{-3}$ & $1.0$  & $\approx10^3$  & $\approx10^3$ \\
Nesterov                       & $10^{-3}$ & $1.0$  & $\approx10^3$  & $\approx10^3$ \\
Steepest descent + line search & --        & $1.0$  & $\approx10^3$  & $\approx10^3$ \\
Adagrad                        & $10^{-2}$ & $1.0$  & $12.5$--$16.3$ & $29$--$35$ \\
RMSprop                        & $10^{-4}$ & $1.19$ & $5.9$          & $16.6$--$16.7$ \\
Adam                           & $10^{-3}$ & $1.0$  & $120$--$123$   & $200$--$245$ \\
L-BFGS                         & --        & $1.0$  & $\approx10^3$  & $\approx10^3$ \\
Adam + L-BFGS                  & $10^{-3}$, -- & $1.0$ & $\approx10^3$ & $\approx10^3$ \\
\hline
\end{tabular}
\end{table}
\section{Contribution of each loss term to the change of the width and shape}
\label{app:push}
We split the loss as $\mathcal L=\sum_k\mathcal L_k$, with $k$ the PDE loss, the initial data loss and the
boundary data loss, each with its weight, and write $g_k=\nabla_\theta\mathcal L_k$. Let $q(\theta)$ be $\ell/\ell^*$
\eqref{eq:width_measure} or $\rho_{\rm s}$ \eqref{eq:rho_s} at $t=0.5$. If a step changes the parameters by
$\delta\theta=\sum_k\delta\theta_k$, where $\delta\theta_k$ depends only on $g_k$, then to first order
$\delta q\approx\sum_kP_k$, with
\begin{equation}
  P_k=\nabla_\theta q\cdot\delta\theta_k ,
  \label{eq:push}
\end{equation}
the contribution of the term $k$; $P_k>0$ means that the term $k$ increases $q$. Both optimizers are of this form.
For Adam \cite{kingma2015adam}, the first moment is linear in the gradients and the second moment $\hat v$ is the
same for all terms, so $\delta\theta_k=-\eta\,\hat m_k/(\sqrt{\hat v}+\varepsilon)$, where $\hat m_k$ is the first
moment of $g_k$ alone. For L-BFGS \cite{liu1989lbfgs}, the two-loop recursion that gives the direction $-Hg$ is
linear in $g$ for fixed stored pairs, and all terms share the line-search step $\tau$, so
$\delta\theta_k=-\tau\,Hg_k$. In both cases $\sum_k\delta\theta_k=\delta\theta$ exactly.

We retrain the symmetric $L^2$ networks of seeds $6$ and $3$ without changing the training, and evaluate $P_k$ every
$10$ steps of Adam and every $10$ iterations of L-BFGS (each L-BFGS iteration may evaluate the loss several times,
so these iterations are not those of Figures~\ref{fig:rho} and~\ref{fig:width}), with $g_k$ and $\nabla_\theta q$
computed by automatic differentiation. The sum
$\sum_kP_k$ agrees with the measured change of $\ell/\ell^*$ with a median relative error below $1\%$. In seed $6$,
between $3\ell^*$ and $\ell^*$, the PDE loss still widens the shock in most iterations, although more than $100$
times more weakly than at widths of tens of $\ell^*$. This widening does not come from the shock itself, the PDE loss at the collocation points more than $0.1$ away from
the shock, which do not depend on its width, widens it as much as the PDE loss at the points near it ($85\%$ and
$89\%$ of the iterations between $1.1\ell^*$ and $3\ell^*$, with similar sizes). In a neural network the width does not change alone, since a step
also changes the position, the speed and the width at other times; the barrier of
Proposition~\ref{prop:stretched} itself is tested in Appendix~\ref{app:frozen}, where the width is the only trained
parameter.

\section{Width varying in time}
\label{app:time}
If the width depends on time, $z=(x\cdot n-X(t))/\ell(t)$ and $\partial z/\partial t=-s/\ell-z\,\ell'/\ell$, with
$\ell'=d\ell/dt$, so the residual of Lemma~\ref{lem:residual} gains one term:
\[
  r=\frac1\ell\Big(G'-\frac{\nu}{\ell}\,\Phi''-\ell'\,z\,\Phi'\Big).
\]
For Burgers' equation with the exact shape, $\Phi=s-\frac{\Delta}{2}\tanh z$, this gives
\[
  E_2=\frac1\ell\Big(A\,a^2+\frac{\Delta^3}{12}\,a\,\ell'+\frac{\pi^2-6}{36}\,\Delta^2\,\ell'^2\Big),
  \qquad a=1-\frac{\ell^*}{\ell},\quad A=\frac{\Delta^4}{60},
\]
which reduces to \eqref{eq:E2E1_main} when $\ell'=0$. Relative to the first term, the second is of order
$5\ell'/(\Delta a)$. For the trained $L^2$ and Huber networks narrower than $30\ell^*$, the median of $|\ell'|$,
estimated from the widths at $t=0.4$, $0.5$, $0.7$ and $1$, is between $0.002$ and $0.006$ (with $\Delta=2$), which
changes $E_2$ at $3\ell^*$ by at most about $2\%$. For the Euler networks of Section~\ref{sec:exp_euler}, $E_2$ keeps the same form with $|\ell'|\approx0.1$--$0.2$ at $t=0.25$, and its maximum near $3$-$4\ell^*$, so the conclusions of Section~\ref{sec:residual} also apply there.

\end{document}